\documentclass[aps,pre,superscriptaddress,twocolumn,floatfix]{revtex4-2}

\usepackage[T1]{fontenc}
\usepackage{lmodern}
\usepackage[utf8]{inputenc}
\usepackage{babel}

\usepackage{amsmath,amssymb,amsfonts}
\usepackage{bm}              
\usepackage{mathtools}       
\usepackage{physics}         

\usepackage{graphicx}
\usepackage{color}
\usepackage{xcolor}
\usepackage{float}
\usepackage{url}

\usepackage{booktabs}
\usepackage{array}

\usepackage{siunitx}
\usepackage[colorlinks=true,
            linkcolor=blue,
            citecolor=blue,
            urlcolor=blue]{hyperref}

\usepackage[normalem]{ulem}

\newif\iflecturalimpia
\lecturalimpiafalse
\definecolor{JoseVFour}{HTML}{00675C}
\colorlet{JOSEVFOUR}{JoseVFour}
\colorlet{RED}{red}
\colorlet{BLUE}{blue}

\DeclareRobustCommand{\cmt}[1]{\iflecturalimpia\else\textcolor{red}{[#1]}\fi}

\DeclareRobustCommand{\josebaja}[1]{}
\definecolor{pink}{HTML}{F4828C}

\begin{document}

\title{Observable-dependent Kovacs memory in colloids under nonequilibrium piston compression}

\author{José López-Molina}
\affiliation{Department of Health Sciences and Technology, ETH Zürich, Zürich 8092, Switzerland}

\author{María L. Jiménez}
\affiliation{Department of Applied Physics, University of Granada, 18071 Granada, Spain}

\author{Joachim Dzubiella}
\email{joachim.dzubiella@physik.uni-freiburg.de}
\thanks{Corresponding author}
\affiliation{Physikalisches Institut, Albert-Ludwigs- Universität Freiburg, D-79104 Freiburg, Germany}

\author{Arturo Moncho-Jordá}
\email{moncho@ugr.es}
\thanks{Corresponding author}
\affiliation{Department of Applied Physics, University of Granada, 18071 Granada, Spain}
\affiliation{Institute
Carlos I for Theoretical and Computational Physics, University of Granada, 18071 Granada, Spain}


\date{\today}

\begin{abstract}
Using dynamical density functional theory, we investigate Kovacs memory effects in a confined hard-sphere colloidal suspension coupled to an overdamped mobile piston. We consider two-step pressure protocols in which the fluid pressure or the piston position is matched to its final equilibrium value at the switching time. Pressure matching leads to an undershoot, whereas position matching leads to an overshoot. The two observables exhibit qualitatively different dependences on piston mobility: the pressure hump is largest at intermediate mobilities, while the position-hump amplitude approaches a finite limiting value at high mobilities. This shows that memory can persist in the fluid structure even when it becomes barely visible in the pressure response. Remarkably, we find that the switching times that yield the largest Kovacs humps are closely related to nonequilibrium thermodynamic quantities: the entropy production rate for pressure matching and an energetic bound constructed from the nonequilibrium excess free energy for position matching.
\end{abstract}

\maketitle

\section{Introduction}

Memory effects are a hallmark of nonequilibrium systems whose state cannot be fully characterized by a small set of instantaneous macroscopic observables. A paradigmatic example is the Kovacs effect, originally discovered in the structural recovery of polymer glasses~\cite{Kovacs1963,KovacsAklonis1979}. In the classical protocol, a system is first driven away from equilibrium and allowed to relax until a chosen macroscopic observable coincides with its equilibrium value under a new set of external conditions. When these conditions are then imposed, the observable does not remain at its equilibrium value, but instead displays a nonmonotonic excursion (the Kovacs hump) before finally relaxing to equilibrium. The effect demonstrates that matching a single macroscopic observable does not imply equilibration of the underlying microscopic state, and therefore provides a sensitive probe of hidden nonequilibrium degrees of freedom and of the history stored by the system~\cite{Keim2019Memory}.

The physical origin of the Kovacs effect has been investigated in a variety of theoretical models. Studies of model glasses, aging liquids, kinetically constrained systems, trap models, and master-equation descriptions have shown that the nonmonotonic response is closely connected to the presence of multiple relaxation time scales and to internal variables that remain out of equilibrium when the monitored observable has already reached its target value~\cite{Bertin2003Kovacs,MossaSciortino2004Kovacs,Aquino2006Kovacs,
PradosBrey2010Kovacs,DiezemannHeuer2011Kovacs,Ibanez2026}. Within this picture, different relaxation modes may contribute with different weights and time scales to the macroscopic observable, so that their transient compensation can make the system appear equilibrated while a slowly relaxing contribution remains hidden. The subsequent loss of this compensation then generates the Kovacs hump. Such behavior also illustrates the limitations of describing nonequilibrium states by a single effective state variable~\cite{PeyrardGarden2020Kovacs}.

Kovacs-like memory is by no means restricted to thermal aging in molecular glasses. Related nonmonotonic responses have been found in driven granular gases~\cite{PradosTrizac2014Kovacs}, disordered mechanical systems~\cite{Lahini2017Memory,MandalTapiasSollich2021}, and active matter~\cite{Kursten2017Kovacs}, among other systems. These results have established the Kovacs protocol as a general tool for probing hidden relaxation processes in systems with separated or distributed dynamical time scales~\cite{Patron2023Memory}. They also raise the question of how the visibility of memory depends on the macroscopic observable used to define and monitor the protocol.

Colloidal systems provide a particularly suitable platform for addressing these questions because their microscopic dynamics and interactions can be controlled over experimentally accessible time scales. Structural-recovery experiments in thermoresponsive colloidal glasses reproduced the main aging protocols introduced by Kovacs and revealed pronounced memory effects under concentration and volume-fraction jumps~\cite{Di2011ColloidalRecovery,PengMcKenna2016ColloidalKovacs}.
Kovacs-like responses have also been reported in aging colloidal gels
subjected to changes in attraction strength, where the nonmonotonic
relaxation was related to a distribution of structural relaxation
rates~\cite{Chen2023ColloidalGelMemory}, and, more recently, in sheared
colloidal glasses, where microscopic non-affine flows were shown to play
an important role in the memory response~\cite{Mandal2025ColloidalKovacs}. These studies demonstrate that colloidal memory can arise from different microscopic mechanisms and under different forms of mechanical or thermodynamic driving.

Of particular relevance to the present work, Groh and Dzubiella~\cite{GrohDzubiella2025Kovacs} recently demonstrated a Kovacs-like effect in dense liquids of responsive colloids subjected to a two-step pressure protocol. In that system, translational dynamics is coupled to an additional internal degree of freedom associated with the particle size, providing distinct relaxation time scales that can encode the previous pressure history. Pressure is controlled by a global barostat that homogeneously rescales the system, so that the resulting relaxation remains spatially homogeneous. This raises a natural complementary question: can a pressure-driven Kovacs effect arise in a simple suspension of nonresponsive particles, without an additional internal particle degree of freedom, when the mechanical perturbation is instead transmitted through a moving boundary?

Here we address this question for a confined hard-sphere colloidal suspension coupled to an overdamped mobile piston. In contrast to a homogeneously barostatted system, the externally imposed pressure acts through the piston, whose motion compresses the suspension from one
boundary and generates strongly inhomogeneous density profiles and diffusive particle currents. The microscopic state is therefore described by a spatially resolved density field whose characteristic relaxation time competes with the mechanical response of the piston. In our previous work~\cite{MonchoJorda2026Piston}, we showed that this competition gives rise to a dynamical crossover from a piston-controlled, nearly quasistatic regime at low piston mobility to a diffusion-limited regime at high mobility. The resulting separation
between the rapid response of the boundary and the slower structural relaxation of the confined fluid provides a natural mechanism by which the instantaneous pressure may attain a prescribed value while the density profile remains far from equilibrium.

In the present work, we exploit this separation of time scales to
investigate Kovacs memory under pressure-controlled compression. We first consider the standard Kovacs two-step protocol with the internal (fluid) pressure as the matched observable: the suspension is compressed at a pressure $P_{\mathrm{top}}$ and the external load is switched to a target value $P_{\mathrm f}$ precisely when the pressure exerted by the fluid on the piston satisfies $P(t_{\mathrm{Kov},P})=P_{\mathrm f}$. Despite this macroscopic matching condition, we find a pronounced nonmonotonic pressure response. By following the time-dependent density profiles and particle currents, we show that the memory is encoded in the spatially inhomogeneous microstructure generated during the first compression stage. Thus, in the present system the hidden degrees of freedom responsible for the Kovacs effect are not internal particle variables, but the unresolved spatial modes of the colloidal density field. We further investigate how this pressure response is connected to irreversibility. Varying the target pressure allows us to select different switching states along the same preparation trajectory, and the strongest pressure hump is found near the time of maximum particle entropy production.

We then construct the analogous Kovacs protocol using the piston position as the matched observable, imposing $L(t_{\mathrm{Kov},L})=L_{\mathrm f}$, where $L_{\mathrm f}=L_{\mathrm{eq}}(P_{\mathrm f})$ is the equilibrium piston position corresponding to the target pressure $P_{\mathrm f}$. The two conditions generally select different switching states and therefore define different protocols, even when the initial and final pressures are identical. The position-matched protocol probes memory through a geometric observable directly related to the confined volume. This is particularly relevant at large piston mobility, where the fluid pressure is strongly constrained by the applied load. We characterize the position overshoot, identify its structural origin, and examine its dependence on the target pressure. In a related study~\cite{CompanionLetter}, we develop a general theoretical framework connecting maximal Kovacs responses to the thermodynamics of linear memory dynamics. In the present study, we investigate the microscopic origin of these responses in a colloidal fluid, their dependence on piston mobility, and their persistence beyond the linear regime. We also use the nonlinear equilibrium equation of state to establish an energetic bound on the piston excursion and assess its usefulness as an energetic selector for identifying the switching time that maximizes the hump amplitude.

\section{Theory}
\label{sec:theory}

The theoretical model follows the DDFT--mobile-piston framework introduced in our previous work~\cite{MonchoJorda2026Piston}. We first summarize the ingredients required to investigate Kovacs memory with pressure and piston position as the matched observables.

\subsection{Dynamical density functional theory}
\label{sec:ddft}

We consider a suspension of $N$ interacting hard spheres of radius $R$ confined by an external potential $V_{\mathrm{ext}}(\mathbf r,t)$. Within dynamical density functional theory (DDFT), the time evolution of the one-body number density $\rho(\mathbf r,t)$ obeys the continuity
equation~\cite{marconi1999dynamic,archer2004,espanol2009,Archer2009}
\begin{equation}
\frac{\partial \rho(\mathbf r,t)}{\partial t} = -\boldsymbol{\nabla}\cdot\mathbf J(\mathbf r,t),
\label{eq:continuity}
\end{equation}
where the particle current for overdamped Brownian dynamics is given by
\begin{equation}
\mathbf J(\mathbf r,t) =
-D\rho(\mathbf r,t) \boldsymbol{\nabla}\left[\beta\mu(\mathbf r,t)\right].
\label{eq:current}
\end{equation}
Here, $D$ is the single-particle diffusion coefficient, $\beta=(k_{\mathrm B}T)^{-1}$, and
\begin{equation}
\mu(\mathbf r,t) = \frac{\delta\mathcal F[\rho]}{\delta\rho(\mathbf r,t)}
\end{equation}
is the instantaneous local chemical potential obtained from the equilibrium free-energy functional evaluated at the time-dependent density profile.

The free-energy functional is written as
\begin{equation}
\mathcal F[\rho] = F_{\mathrm{id}}[\rho] + F_{\mathrm{ex}}[\rho] +
\int d\mathbf r\,\rho(\mathbf r,t)V_{\mathrm{ext}}(\mathbf r,t),
\label{eq:free_energy}
\end{equation}
where
\begin{equation}
\beta F_{\mathrm{id}}[\rho] = \int d\mathbf r\, \rho(\mathbf r,t)\left[
\ln\left(\rho(\mathbf r,t)\Lambda^3\right)-1
\right]
\end{equation}
is the ideal-gas contribution and $F_{\mathrm{ex}}[\rho]$ accounts for hard-sphere correlations. For the latter, we employ the White Bear Mark II version (WBII) of fundamental measure theory~\cite{rosenfeld1989free,hansengoos2006density,roth2010fundamental}, which provides an accurate description of strongly inhomogeneous hard-sphere fluids under confinement.

The resulting DDFT equation can therefore be written as
\begin{equation}
\frac{\partial\rho}{\partial t} =
D\boldsymbol{\nabla}\cdot \left[ \boldsymbol{\nabla}\rho +
\rho\boldsymbol{\nabla} \left( \frac{\delta\beta F_{\mathrm{ex}}[\rho]}{\delta\rho} +
\beta V_{\mathrm{ext}}(\mathbf r,t) \right) \right].
\label{eq:ddft}
\end{equation}
Equation~\eqref{eq:ddft} relies on the adiabatic approximation of DDFT: the instantaneous correlations of the nonequilibrium system are approximated by those of an equilibrium system having the same one-body density profile. Hydrodynamic interactions, inertia, and superadiabatic contributions are neglected~\cite{Schmidt2022}. A more detailed discussion of these approximations for the present piston-driven geometry can be found in Ref.~\cite{MonchoJorda2026Piston}.

\subsection{Coupling to an overdamped mobile piston}
\label{sec:piston}

The suspension is confined in the $z$-direction between two parallel repulsive walls of area $A$. The left wall is fixed at $z=0$, whereas the right wall acts as a mobile piston located at $z=L(t)$. Therefore, $L(t)$ represents the instantaneous distance between the fixed wall and the mobile piston. Translational invariance in the lateral directions reduces the problem to a one-dimensional density field, $\rho(\mathbf r,t)=\rho(z,t)$. The external potential can then be written as
\begin{equation}
V_{\mathrm{ext}}(z,t) = V_{\mathrm L}(z) + V_{\mathrm R}(z,L(t)).
\label{eq:vext}
\end{equation}
The wall potentials are specified explicitly in Sec.~\ref{sec:numerical}. The instantaneous pressure exerted by the colloidal suspension on the mobile piston is
\begin{equation}
P_{\mathrm R}(t) = \int_R^{L(t)-R} dz\, \rho(z,t) \frac{\partial V_{\mathrm R}(z,t)}{\partial z}.
\label{eq:pressure}
\end{equation}
In the following, for simplicity, we denote this quantity by $P(t)\equiv P_{\mathrm R}(t)$.

The piston dynamics is assumed to be overdamped and obeys the linear mobility law
\begin{equation}
\frac{dL(t)}{dt} = K\left(P(t)-P_{\mathrm{ext}}(t)\right),
\label{eq:piston}
\end{equation}
where $K=A/\xi$ is the piston mobility, with $\xi$ its friction coefficient, and $P_{\mathrm{ext}}(t)$ is the externally imposed pressure. Thus, the piston moves in response to the instantaneous pressure imbalance between the confined suspension and the external load. The mobility $K$ sets the relative time scale between the mechanical response of the piston and the diffusive structural relaxation of the colloidal fluid. Equation~\eqref{eq:piston} also gives $P(t)=P_{\mathrm{ext}}(t)+\dot L(t)/K$, so that a measurement of the piston trajectory can in principle provide an indirect pressure measurement.

\subsection{Compression protocols}
\label{sec:protocols}

\begin{figure}[t]
    \centering
    \includegraphics[width=\columnwidth]{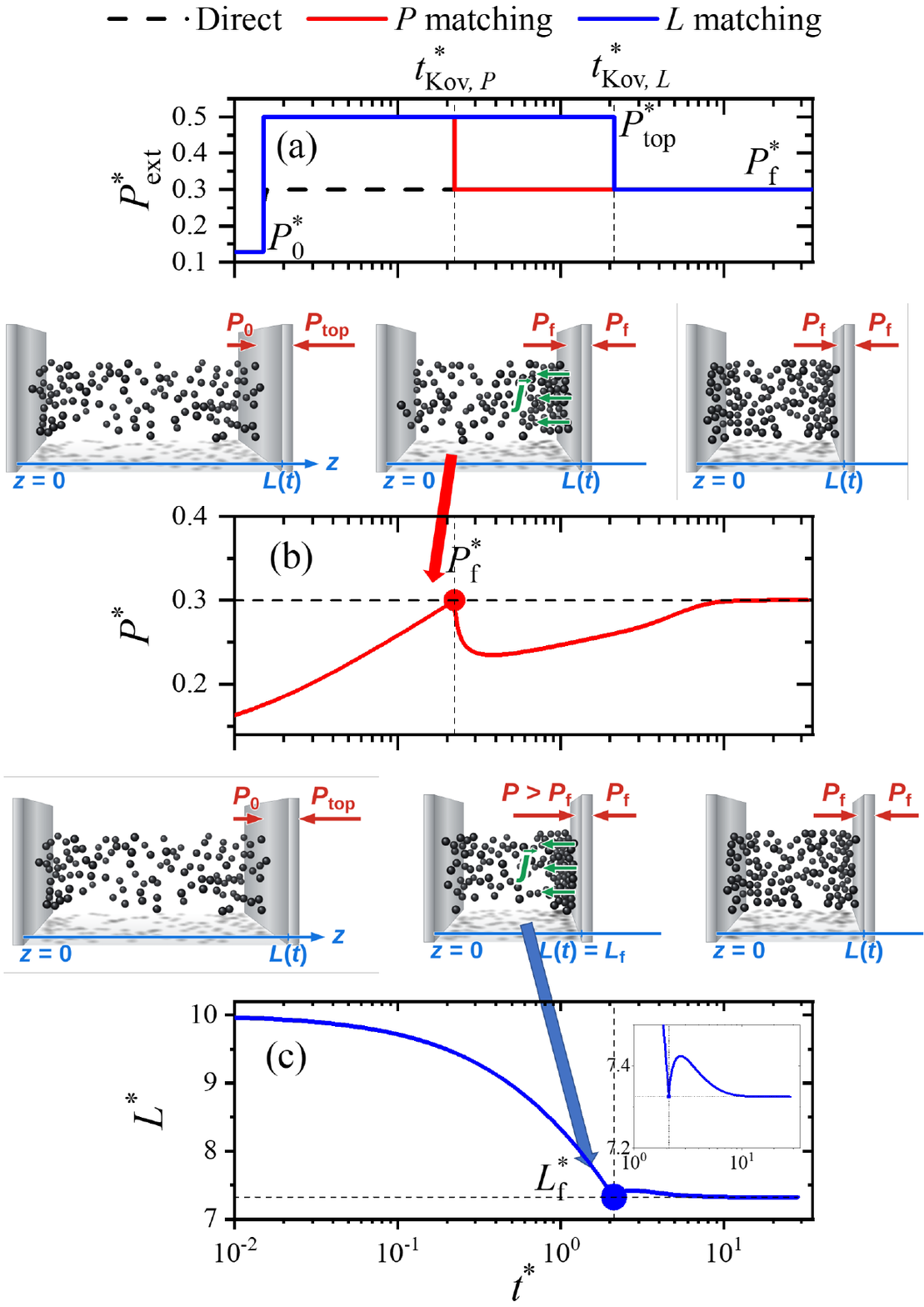}
    \caption{
    Pressure-driven protocols and their matching conditions, illustrated for $K^*=10$, $P_{\mathrm{top}}^*=0.5$, and $P_{\mathrm f}^*=0.3$. (a) External load for direct compression, pressure matching, and position matching. (b) Fluid pressure under the pressure-matched protocol, with $P(t_{\mathrm{Kov},P})=P_{\mathrm f}$. (c) Piston position under the position-matched protocol, with $L(t_{\mathrm{Kov},L})=L_{\mathrm f}$. Vertical lines mark the respective switches. Matching one observable does not match the full state.}
    \label{fig:protocols}
\end{figure}

The system is initially prepared in equilibrium at a pressure
$P_0$. We consider different compression protocols that drive the suspension from this initial state toward a final equilibrium state characterized by a target pressure $P_{\mathrm f}>P_0$. A schematic representation of the different protocols considered in this work is shown in Fig.~\ref{fig:protocols}. Note that the reduced variables $P^*$, $L^*$ and $t^*$ are used in these figures and throughout the rest of the paper (see Sec.~\ref{sec:reduced_variables}).

As a reference, we first consider a (one-step) \emph{direct relaxation protocol} in which the external pressure is instantaneously changed at $t=0$ from $P_0$ to the target value $P_{\mathrm f}$ and subsequently kept constant,
\begin{equation}
P_{\mathrm{ext}}(t)=P_{\mathrm f}, \qquad t>0. \label{eq:direct_protocol}
\end{equation}
The system then relaxes monotonically toward the equilibrium state corresponding to $P_{\mathrm f}$.

To construct the Kovacs protocol, we introduce a maximum driving pressure $P_{\mathrm{top}}>P_{\mathrm f}$. At $t=0$, the external pressure is first changed from $P_0$ to $P_{\mathrm{top}}$, so that the system initially follows the same nonequilibrium trajectory as a direct compression performed at $P_{\mathrm{ext}}=P_{\mathrm{top}}$.

In the \emph{pressure-matched Kovacs protocol}, the external pressure is switched from $P_{\mathrm{top}}$ to $P_{\mathrm f}$ at the time $t_{\mathrm{Kov},P}$ at which the instantaneous pressure exerted by the colloidal suspension on the piston first reaches the target value,
\begin{equation}
P(t_{\mathrm{Kov},P})=P_{\mathrm f}.
\label{eq:kovacs_condition}
\end{equation}
Accordingly,
\begin{equation}
P_{\mathrm{ext}}(t) =
\begin{cases}
P_{\mathrm{top}} & 0<t<t_{\mathrm{Kov},P}\\[2mm]
P_{\mathrm f} & t\geq t_{\mathrm{Kov},P}
\end{cases}
\label{eq:kovacs_protocol}
\end{equation}
Although the instantaneous pressure coincides with its final equilibrium value at the switching time, the microscopic state of the colloidal fluid does not, in general, correspond to the equilibrium state at $P_{\mathrm f}$. In particular,
\begin{equation}
\rho(z,t_{\mathrm{Kov},P})
\neq
\rho_{\mathrm{eq}}(z;P_{\mathrm f}),
\label{eq:hidden_noneq}
\end{equation}
and the subsequent relaxation retains memory of the previous compression history. As illustrated schematically in Fig.~\ref{fig:protocols}, this hidden structural nonequilibrium gives rise to a nonmonotonic pressure response: after the switch, $P(t)$ decreases below $P_{\mathrm f}$, reaches a minimum $P_\mathrm{hump}$, and subsequently relaxes back toward the target pressure. The magnitude of this Kovacs hump is characterized by $\Delta P=P_{\mathrm f}-P_\mathrm{hump}$.

For the \emph{position-matched Kovacs protocol}, the same two pressure levels are used, but the switch is performed when the instantaneous piston position first reaches its final equilibrium value:
\begin{equation}
L(t_{\mathrm{Kov},L})=L_{\mathrm f}=L_{\mathrm{eq}}(P_{\mathrm f}),
\label{eq:length_matching}
\end{equation}
where $t_{\mathrm{Kov},L}$ is the position-matched switching time. The external load is then held fixed at $P_\mathrm{f}$. The density field need not be equilibrated under either condition. In particular, position matching does not require $P(t_{\mathrm{Kov},L})=P_{\mathrm f}$, and therefore does not generally stop the piston immediately after the switch. In fact, an overshoot is observed (see the inset in Fig.~\ref{fig:protocols}(c)) with an amplitude given by $\Delta L=L_\mathrm{hump}-L_\mathrm{f}$, where $L_\mathrm{hump}$ is the maximum wall-to-piston distance after switching to the final target pressure.


\subsection{Nonequilibrium thermodynamics}
\label{sec:thermodynamics}

Within the DDFT framework adopted here, the irreversible entropy production rate associated with the diffusive particle currents is \cite{Seifert_2012, Schmidt2022,MonchoJorda2026Piston}
\begin{equation}
\frac{\dot S(t)}{k_{\mathrm B}} = A\int_R^{L(t)-R} dz\, \frac{J(z,t)^2} {D\rho(z,t)},
\label{eq:entropy_production}
\end{equation}
and is non-negative. This is the irreversible entropy production of the colloidal fluid; it excludes the frictional dissipation of the piston and is not the time derivative of the fluid configurational entropy. The total dissipation also contains the frictional loss of the piston, $AK(P-P_{\mathrm{ext}})^2=A\dot L^2/K$. This term is fixed by the piston trajectory alone and carries no independent information on the state of the fluid. We therefore focus on $\dot S$, which quantifies the dissipation associated with the relaxation of the density field in which the memory is stored. 

The instantaneous mechanical power transferred by the moving piston to the colloidal suspension is $\dot W(t) = -A P(t)\dot L(t)$, or, using Eq.~\eqref{eq:piston},
\begin{equation}
\dot W(t) = -AK P(t) \left[ P(t)-P_{\mathrm{ext}}(t) \right].
\label{eq:power_K}
\end{equation}

The time evolution of the nonequilibrium free energy then satisfies
\begin{equation}
\frac{d\,\beta\mathcal F[\rho;t]}{dt} = -\frac{\dot S(t)}{k_{\mathrm B}} + \beta\dot W(t).
\label{eq:free_energy_balance}
\end{equation}
Note that the DDFT approach neglects superadiabatic contributions to the dissipation~\cite{Schmidt2022}.
Integrating Eq.~\eqref{eq:free_energy_balance} between the initial and final equilibrium states yields
\begin{equation}
\beta\Delta\mathcal F_{\mathrm{eq}} = -\frac{\Delta S}{k_{\mathrm B}} + \beta\Delta W,
\label{eq:integrated_balance}
\end{equation}
with
\begin{equation}
\Delta S = \int_0^{\tau_{\mathrm{eq}}} dt\,\dot S(t), \qquad \Delta W = \int_0^{\tau_{\mathrm{eq}}}
dt\,\dot W(t).
\label{eq:integrated_quantities}
\end{equation}
where $\tau_\mathrm{eq}$ is the time required to reach the equilibrium state. All protocols connecting the same initial and final equilibrium states have the same value of $\Delta\mathcal F_{\mathrm{eq}}$. Consequently, protocol-dependent variations in the irreversible entropy production $\Delta S$ must be accompanied by corresponding variations in the mechanical work $\Delta W$. This relation will be used below to compare the thermodynamic cost of the different compression protocols.

\section{Numerical procedure and observables}
\label{sec:numerical}

The numerical implementation closely follows that developed in Ref.~\cite{MonchoJorda2026Piston}. The interaction of the particles with the two confining walls is represented by short-ranged repulsive
potentials,
\begin{align}
V_{\mathrm L}(z)&=V_0 \left[1-\tanh\left(\lambda(z-R)\right)\right],
\label{eq:VL}
\\
V_{\mathrm R}(z,L(t))&= V_0 \left[ 1-\tanh\left(\lambda(L(t)-z-R)\right) \right],
\label{eq:VR}
\end{align}
with $\beta V_0=50$ and $\lambda R=5$. For these parameters, the potentials are sufficiently steep that the walls are effectively impenetrable on the numerical scale.

The coupled DDFT and piston equations are solved self-consistently on a uniform grid with $\Delta z^*=0.01$. The pressure-matched results inherited from the original implementation use an explicit finite-difference scheme with a constant time step $\Delta t^*=10^{-6}$. The position-matched calculations, the protocol illustration, and the independent check of integrated fluid entropy and work use a conservative Scharfetter--Gummel discretization of the particle current and adaptive backward differentiation formulas for the coupled density and piston equations. Relative and absolute integration tolerances are $10^{-9}$ and $2\times10^{-12}$, respectively, and are tightened to $10^{-10}$ and $2\times10^{-13}$ for the refined position-hump maxima, the energetic selector, and the position-matched entropy and work. For the latter integrals, we use six-point Gauss quadrature on each adaptive time interval, splitting the integral at the pressure switch. Independent integrations of the two reference protocols at the 13 common values of the piston mobility reproduce the original plotted values to within $0.003$ in reduced units. Both implementations use the same WBII functional, wall potentials, and conserved particle number. The piston is represented through its time-dependent external potential rather than as a moving numerical boundary.

\subsection{Reduced variables and system parameters}
\label{sec:reduced_variables}

Throughout this work, all physical quantities are expressed in reduced units. We take the particle radius $R$ as the unit of length, the Brownian time $\tau_{\mathrm B}=R^2/D$ as the unit of time, and the thermal energy $k_{\mathrm B}T$ as the unit of energy. Accordingly, the reduced spatial coordinate, piston position, and time are defined as $z^*=z/R$, $L^*=L/R$, and $t^*=t/\tau_{\mathrm B}$, respectively. The reduced number density and particle current are $\rho^*(z,t)=R^3\rho(z,t)$ and $J^*(z,t)=R^2\tau_{\mathrm B}J(z,t)$, whereas the material-average fluid velocity is expressed as
$\langle v^*(t)\rangle=(\tau_{\mathrm B}/R)\langle v(t)\rangle$.

Pressures are nondimensionalized using the thermal pressure scale, $P^*=\beta R^3P$, while the reduced piston mobility is defined as $K^*=(\tau_{\mathrm B}/\beta R^4)K$. For the nonequilibrium thermodynamic quantities per unit transverse area, we use $\dot W^*=\beta\tau_{\mathrm B}R^2\dot W/A$ and $\Delta W^*=\beta R^2\Delta W/A$ for the instantaneous power input and the total mechanical work, respectively. Similarly, the reduced entropy production rate and total fluid entropy production are defined as $\dot S^*/k_{\mathrm B}=(\tau_{\mathrm B}R^2/A)(\dot S/k_{\mathrm B})$ and
$\Delta S^*/k_{\mathrm B}=(R^2/A)(\Delta S/k_{\mathrm B})$.

Unless otherwise stated, the system is initially prepared in equilibrium with a reduced wall separation $L_0^*=10$, a mean particle density $\rho_0^*=0.05$, and an initial pressure $P_0^*=0.12833$, as in our previous study~\cite{MonchoJorda2026Piston}. Accounting for the regions of width $R$ adjacent to each wall that are inaccessible to the particle centers, these parameters correspond to a conserved number of particles per unit transverse area $N/A=\rho_0(L_0-2R)=0.4R^{-2}$.

The maximum pressure used during the first stage of the two-step compression protocols is $P_{\mathrm{top}}^*=0.5$. Unless otherwise specified, the target pressure is fixed at $P_{\mathrm f}^*=0.3$. The dependence on the target pressure is examined separately by varying $P_{\mathrm f}$ between $P_0$ and $P_{\mathrm{top}}$. Finally, piston mobilities spanning six decades, $10^{-2}\leq K^*\leq10^4$, are considered in order to explore regimes ranging from slow, nearly quasistatic piston motion to strongly driven compression dominated by the intrinsic diffusive relaxation of the colloidal suspension.

\subsection{Kovacs amplitudes and switching times}
\label{sec:observables}

For the pressure-matched protocol, the hump amplitude is $\Delta P=P_{\mathrm f}-P_\mathrm{hump}$, where $P_\mathrm{hump}=\min_{t>t_{\mathrm{Kov},P}}P(t)$ and $t_{\mathrm{Kov,P}}$ is the time at which $P(t_{\mathrm{Kov},P})=P_\mathrm{f}$. For the position-matched protocol, the hump is given by $\Delta L=L_\mathrm{hump}-L_\mathrm{f}$, where $L_\mathrm{hump}=\max_{t>t_{\mathrm{Kov},L}}L(t)$, and $t_{\mathrm{Kov},L}$ satisfies the matching condition $L(t_{\mathrm{Kov},L})=L_\mathrm{f}$. For the reference target $P_{\mathrm f}^*=0.3$, the equilibrium piston position is $L_{\mathrm f}^*=7.3255$.

Equilibrium reference profiles at fixed $L$ are obtained by minimizing the complete free-energy functional at fixed $N/A$. For the energetic construction below, the equilibrium equation of state is interpolated and integrated numerically, extending the equilibrium table as needed to cover the virtual excursions entering the bound. The local displacement maximum is located by the zero of $\dot L$ after the switch. A broad scan over switching states is followed by scalar refinement of both the actual and predicted maxima. For the extended mobility sweep, we use full preparation trajectories to bracket the maxima. Where a pilot grid with $\Delta z^*=0.02$ was used for bracketing, both maxima and the hump height at the selected switch were subsequently evaluated at $\Delta z^*=0.01$. For $K^*=1$, $10$, and $10^4$, changing the spatial grid from $\Delta z^*=0.02$ to $0.01$ changes these refined times by less than $0.3\%$; this comparison does not constitute an extrapolation to the continuum limit. Additional calculations for smaller pressure jumps at $P_{\mathrm{top}}^*=0.3$ and $0.15$ use $\Delta z^*=0.02$.

\section{Pressure-matched Kovacs response}
\label{sec:results}

\subsection{Pressure memory and microscopic origin}
\label{sec:kovacs_memory}

\begin{figure}[ht!]
	\centering
	\includegraphics[width=1\linewidth]{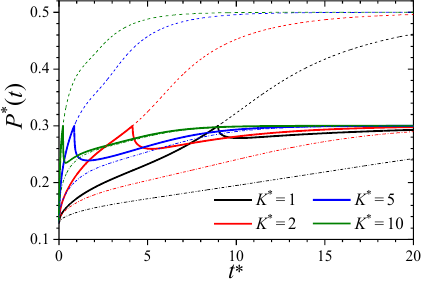}
	\caption{Time evolution of the pressure exerted by the colloidal suspension on the mobile piston for $K^*=1$, $2$, $5$, and $10$. Solid lines correspond to the Kovacs two-step protocol, in which the external pressure is initially set to $P_{\mathrm{top}}^*=0.5$ and switched to $P_{\mathrm f}^*=0.3$ when $P^*(t)=P_{\mathrm f}^*$. Dash-dotted lines show the direct relaxation protocol with $P_{\mathrm{ext}}^*=P_{\mathrm f}^*=0.3$, whereas dashed lines correspond to direct compression with $P_{\mathrm{ext}}^*=P_{\mathrm{top}}^*=0.5$. The nonmonotonic pressure response following the switch reveals the Kovacs hump.}
	\label{fig:Kovacs_examples}
\end{figure}

We begin our analysis by considering the pressure-matched Kovacs protocol.
The resulting pressure evolution is shown in Fig.~\ref{fig:Kovacs_examples} for $K^*=1$, $2$, $5$, and $10$, together with the corresponding direct compression protocols to $P_{\mathrm{top}}^*=0.5$ (dashed lines) and
$P_{\mathrm f}^*=0.3$ (dash-dotted lines), which serve as reference trajectories. For all the values of $K^*$ considered, the pressure exhibits a nonmonotonic response after the switch, as anticipated in
Fig.~\ref{fig:protocols}(b). Although the external pressure is switched from $P_{\mathrm{top}}$ to $P_{\mathrm f}$ precisely when $P(t)=P_{\mathrm f}$, the internal pressure subsequently decreases below its target value, reaches a minimum $P_\mathrm{hump}$, and then gradually recovers to its final equilibrium value. 


This behavior is in sharp contrast with the direct relaxation with $P_{\mathrm{ext}}=P_{\mathrm f}$ for which the pressure simply evolves monotonically towards its final
equilibrium value. The comparison demonstrates that the condition $P(t_{\mathrm{Kov}})=P_{\mathrm f}$ is not sufficient to guarantee that the system has reached the equilibrium state associated with $P_{\mathrm f}$. Rather, at the switching time the colloidal suspension
still retains memory of the preceding compression stage under the higher external pressure $P_{\mathrm{top}}$. The direct-compression curves to $P_{\mathrm{top}}$ are also included as a useful reference, since they define the trajectory from which the switching time $t_{\mathrm{Kov}}$ is selected.

Fig.~\ref{fig:Kovacs_examples} further shows that the Kovacs hump shifts toward shorter times as $K^*$ increases, reflecting the faster pressure buildup previously discussed for the direct compression protocol. Increasing the piston mobility allows the system to reach the pressure-matching condition $P(t)=P_{\mathrm f}$ at shorter times, thereby advancing both the switching time and the subsequent Kovacs response. Interestingly, the hump amplitude $\Delta P$ exhibits a nonmonotonic dependence on $K^*$, revealing that increasing the piston mobility does not necessarily enhance the memory effect. This dependence will be examined in detail in the next subsection.


From a physical viewpoint, the Kovacs hump arises because at $t_{\mathrm{Kov}}$ the macroscopic pressure has already reached its target value, whereas neither the microscopic density profile nor the piston position has reached its equilibrium value corresponding to $P_{\mathrm f}$. The subsequent pressure undershoot therefore reflects the structural readjustment of the confined colloidal fluid after the switch. This indicates that the state of the system cannot be controlled by a single external observable. As we show below, this hidden nonequilibrium becomes increasingly important as the dynamics departs from the quasistatic regime.

\begin{figure*}[ht!]
	\centering
	\includegraphics[width=\textwidth]{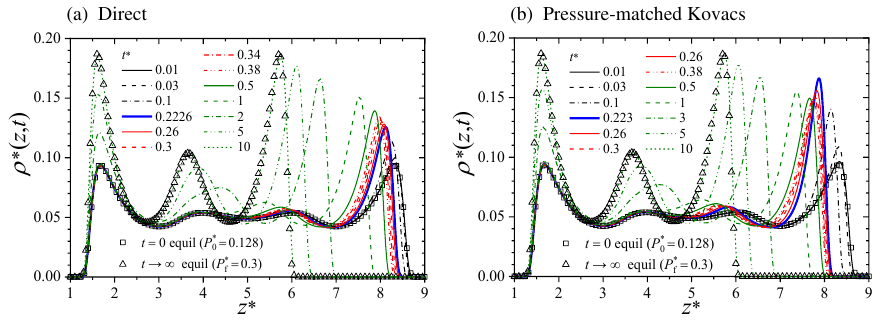}
	\caption[Density profiles under direct and pressure-matched compression.]{Density profiles across the slit for $K^*=10$ and $P_{\mathrm f}^*=0.3$ during (a) direct compression and (b) pressure-matched Kovacs compression from $P_{\mathrm{top}}^*=0.5$. In both panels, the black curves correspond to times preceding the Kovacs switch, whereas the blue curves correspond to the switching time. Red and green identify the times of pressure decrease and recovery, respectively, in (b). Squares and triangles show the initial and final equilibrium profiles.}
    \label{fig:density_profiles}
\end{figure*}

Fig.~\ref{fig:density_profiles} shows how the colloidal density profiles evolve during the two protocols for $K^*=10$ and $P_\mathrm{f}^*=0.3$. The direct protocol, shown in Fig.~\ref{fig:density_profiles}(a), provides the reference. As the piston moves inward, particles accumulate in the vicinity of the mobile wall, giving rise to a pronounced density peak. This accumulation is much stronger than that observed near the fixed (left) wall, reflecting the nonequilibrium asymmetry induced by the motion of the piston. Under the direct protocol, the height of this near-piston peak increases monotonically as compression proceeds and gradually approaches its final equilibrium value.

A qualitatively different behavior is observed for the Kovacs protocol, as shown in Fig.~\ref{fig:density_profiles}(b). During the first stage, while $P_{\mathrm{ext}}=P_{\mathrm{top}}$, the rapid motion of the piston produces a stronger accumulation of particles near the mobile boundary, as observed from the comparison of the blue curves in both Figs.~\ref{fig:density_profiles}(a) and (b). At the pressure-matching switch ($t_{\mathrm{Kov},P}^*\simeq 0.22$), the instantaneous pressure has reached $P_{\mathrm f}$ and the external pressure is therefore switched from $P_{\mathrm{top}}$ to $P_{\mathrm f}$. Since $P(t_{\mathrm{Kov},P})=P_{\mathrm f}$, Eq.~\eqref{eq:piston} implies that the piston velocity instantaneously vanishes, $\dot L(t_{\mathrm{Kov},P})=0$. 
Nevertheless, the density field at this instant is still strongly nonequilibrium and differs markedly from the equilibrium profile corresponding to $P_{\mathrm f}$. 
Although the piston momentarily stops, the diffusive particle currents do not vanish. The strongly distorted density profile continues to relax, redistributing particles away from the piston and toward the interior of the slit. As a consequence, the near-wall density peak decreases after the switch. Since the pressure exerted on the piston is directly determined by the density distribution within the wall-particle interaction region (see Eq.~\eqref{eq:pressure}), this depletion reduces $P(t)$ below $P_{\mathrm f}$, thereby providing the microscopic origin of the descending branch of the
Kovacs hump (red curves in Fig.~\ref{fig:density_profiles}(b)).

Once $P(t)<P_{\mathrm f}$, the pressure imbalance is restored and the piston equation of motion gives $\dot L<0$. The piston therefore resumes its inward motion, compressing the suspension again. This renewed compression progressively rebuilds the particle accumulation close to the mobile wall, so that the near-piston density peak starts to increase again (green curves in Fig.~\ref{fig:density_profiles}(b)). The pressure consequently passes through its minimum and then recovers toward $P_{\mathrm f}$, while the entire density profile gradually approaches its final equilibrium form. At later times, the time-dependent density profiles for both the pressure-matched and direct relaxation protocols approach one another, and their pressure trajectories become similar. This convergence reflects the decay of the preparation-dependent difference between the two trajectories; it does not imply that either profile has already reached equilibrium. 

\begin{figure}[ht!]
	\centering
	\includegraphics[width=1\linewidth]{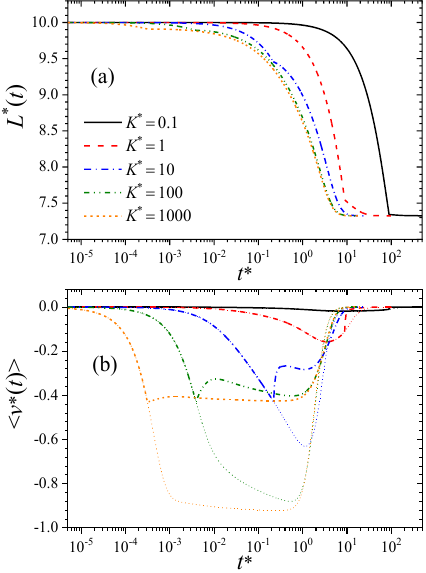}
	\caption{(a) Time evolution of the piston position, $L(t)$, for $K^*=0.1$, $1$, $10$, $100$, and $1000$ under the Kovacs two-step compression protocol with $P_{\mathrm f}^*=0.3$. The locally flat regions mark the switching times $t_{\mathrm{Kov},P}$, at which $P(t_{\mathrm{Kov},P})=P_{\mathrm f}$ and the piston velocity instantaneously vanishes. (b) Time evolution of the material-average velocity of the colloidal suspension for the same values of $K^*$. Highlighted curves correspond to the Kovacs two-step protocol, whereas the thin dotted curves show the direct compression with $P_{\mathrm{ext}}^*=P_{\mathrm{top}}^*=0.5$. The rebound of the mean velocity following the switch provides an additional dynamical signature of the Kovacs memory effect.}
	\label{fig:L_v}
\end{figure}

Figure ~\ref{fig:L_v}(a) shows the time evolution of the piston position $L(t)$ for values of $K^*$ from $0.1$ to $1000$, using the two-step protocol. In all cases, $L(t)$ decreases monotonically from its initial value toward the final equilibrium separation, as expected for an overall compression process. Increasing the piston mobility shifts the compression dynamics toward progressively shorter times. At large $K$, the curves approach the high-mobility limiting behavior discussed in Ref.~\cite{MonchoJorda2026Piston}, reflecting the crossover from piston-controlled dynamics to a regime ultimately limited by the diffusive relaxation of the confined fluid.

A distinctive signature of the two-step protocol is nevertheless visible in the evolution of $L(t)$. For all the values of $K^*$ considered, the curves exhibit a locally flat region at the switching time
$t=t_{\mathrm{Kov},P}$, confirming that the piston velocity momentarily vanishes, as discussed above. Importantly, the piston does not subsequently reverse its direction: as the pressure drops below $P_{\mathrm f}$ during the Kovacs undershoot (and therefore $\dot L<0$), the piston resumes its inward motion. Thus, under the pressure-matching condition, memory modifies the rate of change of $L(t)$ without producing a position overshoot.


The mean velocity of the colloidal particles, $\langle v(t)\rangle$, is shown in Fig.~\ref{fig:L_v}(b). During the main compression stage, $\langle v(t)\rangle$ remains negative, reflecting the net particle transport toward the fixed left wall. The dotted curves correspond to the direct-compression reference with
$P_{\mathrm{ext}}^*=P_{\mathrm{top}}^*$. In this case, the magnitude of the mean velocity initially increases from zero as the piston compresses the fluid and eventually decays back to zero as the system approaches equilibrium and the particle currents vanish. As observed, increasing the piston mobility does not lead to an unbounded increase in the mean particle velocity. For sufficiently large $K^*$, particle transport becomes diffusion-limited, giving rise to an extended intermediate plateau in the direct-compression curves. The corresponding plateau velocity can be estimated as
$\langle v(t)\rangle_{\mathrm{plateau}}
\simeq -(AD/N)(P_{\mathrm{top}}-P_0)$,
as derived in Ref.~\cite{MonchoJorda2026Piston}.
This saturation reflects the crossover from piston-controlled to diffusion-controlled compression dynamics.


The highlighted curves reveal the additional effect introduced by the Kovacs switch. At $t=t_{\mathrm{Kov},P}$, the sudden reduction of the external pressure from $P_{\mathrm{top}}$ to $P_{\mathrm f}$ strongly weakens the mechanical driving. As a result, the magnitude of $\langle v(t)\rangle$ decreases, giving rise to a transient rebound. The velocity, however, does not vanish at the switching time even though $\dot L(t_{\mathrm{Kov},P})=0$. 
As the pressure subsequently falls below $P_{\mathrm f}$, the piston resumes its inward motion and the magnitude of $\langle v(t)\rangle$ increases again. At later times, both the mechanical driving and the remaining structural inhomogeneities progressively disappear, and
$\langle v(t)\rangle$ finally relaxes to zero. The rebound of the mean velocity therefore constitutes a second dynamical manifestation of the Kovacs memory effect, complementary to the pressure hump shown in
Fig.~\ref{fig:Kovacs_examples}. Both originate from the same underlying mechanism: at the switching time the macroscopic pressure has reached its target value, whereas the microscopic density and current fields still
retain memory of the preceding compression at $P_{\mathrm{top}}$.

\begin{figure}[ht!]
	\centering
	\includegraphics[width=1\linewidth]{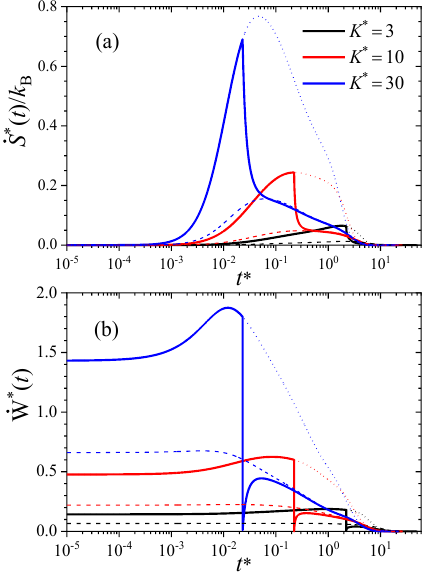}
	\caption{(a) Time evolution of the fluid entropy production rate per unit area, $\dot S(t)/k_{\mathrm B}$, for $K^*=3$, $10$, and $30$. (b) Corresponding instantaneous mechanical power injected by the piston, $\dot W(t)$. Highlighted solid curves correspond to the Kovacs two-step protocol with $P_{\mathrm f}^*=0.3$, dashed curves to the direct relaxation with $P_{\mathrm{ext}}^*=P_{\mathrm f}^*=0.3$, and dotted curves to the direct compression with $P_{\mathrm{ext}}^*=P_{\mathrm{top}}^*=0.5$. The particle entropy-production rate decreases rapidly after the Kovacs switch, whereas the injected power vanishes immediately as the piston momentarily comes to rest.}
	\label{fig:S_W}
\end{figure}

\subsection{Nonequilibrium thermodynamics}
\label{sec:thermodynamics_results}

We now examine the thermodynamic consequences of the Kovacs protocol. Figure~\ref{fig:S_W}(a) shows the entropy production rate per unit area, $\dot S(t)/k_{\mathrm B}$, for $K^*=3$, $10$, and $30$. Recall that $\dot{S}$ is defined as the rate of entropy production associated with dissipation within the fluid, excluding the contribution arising from the motion of the piston. 
For the direct compression protocols to $P_{\mathrm{ext}}^*=0.3$ and $P_{\mathrm{ext}}^*=0.5$ (dashed and dotted lines, respectively), the onset of piston motion generates nonequilibrium density gradients
and associated particle currents, leading to an initial increase in the entropy production rate. The latter reaches a maximum before gradually decaying to zero as the system approaches its final equilibrium state. This behavior was analyzed in detail in Ref.~\cite{MonchoJorda2026Piston}. Increasing the piston mobility shifts the maximum toward earlier times and enhances its magnitude, reflecting a faster and more intense dissipative reorganization of the confined fluid. Similarly, at fixed piston mobility, compression under a higher external pressure ($P_{\mathrm{ext}}^*=0.5$) induces stronger particle currents and, consequently, a higher peak in $\dot S(t)$.

Before the switching time, the Kovacs protocol (solid lines) is identical to the direct compression to $P_\mathrm{top}$, and therefore the corresponding entropy production rates follow exactly the same trajectory. At $t=t_{\mathrm{Kov},P}$, the resulting suppression of the piston motion weakens the subsequent driving of the fluid, leading to the rapid decrease of $\dot{S}(t)$ observed in Fig.~\ref{fig:S_W}(a). Note that $\dot{S}(t)$ does not vanish, despite the piston being momentarily at rest, since the nonequilibrium diffusive currents persist. Dissipation therefore continues even in the absence of piston motion. At sufficiently long times, the evolution approaches that of the direct relaxation to $P_\mathrm{f}^*$. This reinforces the role of the density profile as the key quantity controlling memory: once it becomes identical to that obtained in the direct protocol, all system observables recover the corresponding direct-protocol behavior.

Similar trends are observed in the instantaneous mechanical power injected by the piston, $\dot W(t)$, shown in
Fig.~\ref{fig:S_W}(b). For the direct compression protocols,
increasing either the piston mobility or the imposed external pressure leads to higher rates of mechanical energy input, as discussed in Ref.~\cite{MonchoJorda2026Piston}. A distinctive feature of the Kovacs protocol is the vanishing of the mechanical
power at the switching time $t_{\mathrm{Kov},P}$, consistent with the momentary arrest of the piston discussed above. As the piston resumes its inward motion, the injected power increases toward a secondary maximum. At later times, $\dot W(t)$ decreases progressively to zero as the piston and the colloidal suspension approach their final equilibrium state, eventually following closely the relaxation associated with the direct relaxation.

\begin{figure}[ht!]
	\centering
	\includegraphics[width=1\linewidth]{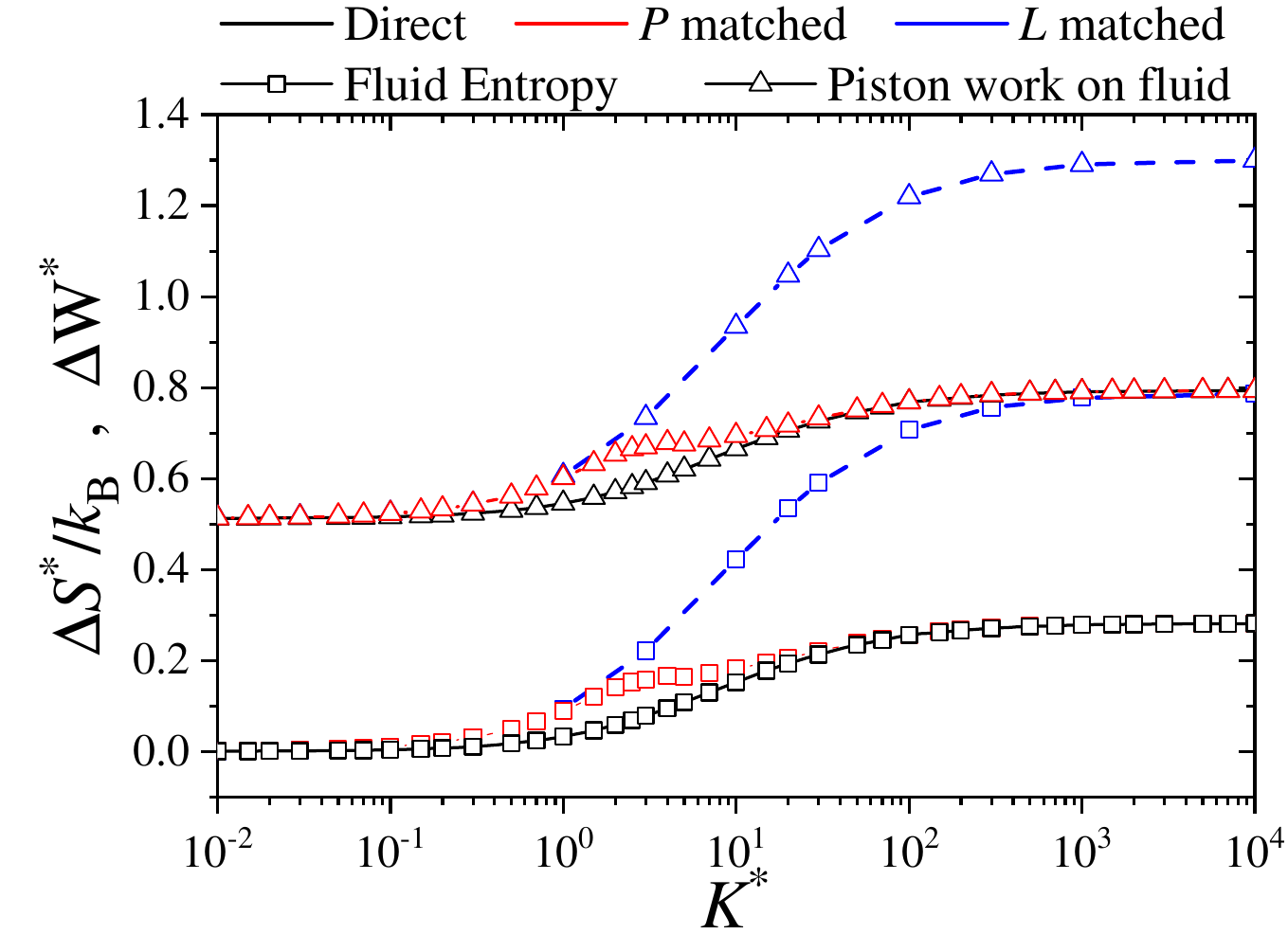}
	\caption[Accumulated fluid entropy and piston work for three protocols.]{Accumulated fluid entropy production $\Delta S^*/k_{\mathrm B}$ (squares) and work performed by the piston on the fluid $\Delta W^*$ (triangles) versus piston mobility. All protocols end at $P_{\mathrm f}^*=0.3$. Black denotes direct compression, red pressure matching, and blue position matching. Both matched protocols use $P_{\mathrm{top}}^*=0.5$ for the first stage. The entropy production accounts only for dissipation associated with diffusive particle currents within the fluid.}
    \label{fig:Delta_SW}
\end{figure}

Fig.~\ref{fig:Delta_SW} compares the total fluid entropy produced and the work performed on the fluid by the piston for three routes to the same final state. These routes share the equilibrium free-energy change, so that $\Delta\mathcal F_{\mathrm{eq}}^*=\Delta W^*-\Delta S^*/k_{\mathrm B}=0.5126$. Differences in work therefore measure differences in fluid dissipation. All three protocols approach reversible compression as $K$ decreases.

At intermediate mobility the pressure-matched protocol produces more fluid entropy than direct compression. Part of the compression then takes place under the higher load $P_{\mathrm{top}}$, which drives stronger particle currents than a direct jump to $P_{\mathrm f}$ [Fig.~\ref{fig:S_W}(a)]. Since $\dot S$ is quadratic in the currents, this faster first stage adds dissipation that the direct route avoids. For sufficiently large piston mobilities, the internal pressure reaches $P_{\mathrm f}$ after only a small piston displacement, before substantial structural reorganization of the confined fluid has taken place. Consequently, the influence of the initial compression stage becomes progressively weaker, and the subsequent
dynamics closely resembles that of direct compression to
$P_{\mathrm f}$. This accounts for the convergence of the
thermodynamic costs of both protocols in the high-mobility limit. 


\subsection{Dependence on the target pressure}
\label{sec:target_pressure}

We next investigate how the Kovacs response depends on the final target pressure. We now vary $P_{\mathrm f}$ over the full interval between the initial equilibrium pressure, $P_0^*=0.12833$, and the first-stage driving pressure, $P_{\mathrm{top}}^*=0.5$, while retaining the standard Kovacs switching condition $P(t_{\mathrm{Kov},P})=P_{\mathrm f}$.

\begin{figure}[ht!]
    \centering
    \includegraphics[width=1\linewidth]{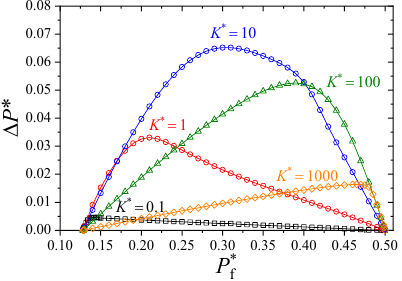}
    \caption{
    Amplitude of the Kovacs pressure hump, $\Delta P=P_{\mathrm f}-P_\mathrm{hump}$, as a function of the target pressure $P_{\mathrm f}$ for $K^*=0.1$, $1$, $10$, $100$, and $1000$. The first-stage external pressure is $P_{\mathrm{top}}^*=0.5$, and the switch to $P_{\mathrm f}$ is performed when $P(t_{\mathrm{Kov},P})=P_{\mathrm f}$. The target pressure is varied between $P_0^*=0.12833$ and $P_{\mathrm{top}}^*=0.5$.}
    \label{fig:DeltaP}
\end{figure}

Fig.~\ref{fig:DeltaP} shows the resulting hump amplitude
$\Delta P$. For every $K$, $\Delta P$ vanishes at both limiting pressures and reaches a maximum at an intermediate value of $P_{\mathrm f}$. For $P_{\mathrm f}=P_0$, the switching condition is already satisfied at $t=0$, so that no first compression stage takes place and no memory can be generated. Conversely, when $P_{\mathrm f}=P_{\mathrm{top}}$, there is no actual pressure change at the switch and the protocol reduces to a direct compression toward $P_{\mathrm{top}}$.

The maximum at intermediate $P_{\mathrm f}$ reflects a competition between the development of nonequilibrium structure during the first stage and the magnitude of the second pressure change. Close to $P_0$, the switch occurs too early for a substantial structural mismatch to develop, whereas close to $P_{\mathrm{top}}$ the pressure jump
$P_{\mathrm{top}}-P_{\mathrm f}$ becomes too small to produce a strong macroscopic response, even though the microscopic density field is still out of equilibrium. The largest hump therefore occurs between these two limits.

Fig.~\ref{fig:DeltaP} also reveals a systematic shift of the maximum: for small $K$ it occurs at target pressures relatively close to $P_0$, whereas increasing $K$ moves it progressively toward $P_{\mathrm{top}}$. This already suggests that the relevant quantity is not $P_{\mathrm f}$ itself, but rather the stage of the direct-compression trajectory at which the pressure switch is performed.

\begin{figure}[ht!]
    \centering
    \includegraphics[width=1\linewidth]{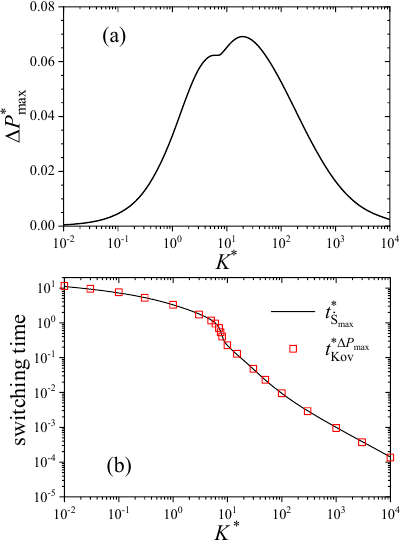}
    \caption{(a) Maximum Kovacs-hump amplitude, $\Delta P_{\max}$, obtained by varying $P_{\mathrm f}$, as a function of the piston mobility $K$. (b) Switching time 
    $t_{\mathrm{Kov}}^{\Delta P_{\max}}$ associated with this maximum (red squares). The solid line shows the time $t_{\dot S,\max}$ at which the entropy production rate reaches its maximum during the direct compression with $P_{\mathrm{ext}}^*=P_{\mathrm{top}}^*=0.5$. The two characteristic times coincide over the entire range of $K$.}
    \label{fig:DeltaPmax}
\end{figure}

This behavior is summarized in Fig.~\ref{fig:DeltaPmax}(a), which shows the maximum hump amplitude obtained by varying $P_{\mathrm f}$ for each $K$. The dependence is strongly nonmonotonic: $\Delta P_{\max}$ vanishes in the low-mobility limit, increases to a maximum around $K\simeq20$, and decreases again at high mobility. The small change in curvature observed in the intermediate-$K$ region is
consistent with the crossover between the piston-controlled and
diffusion-limited dynamical regimes discussed above.

An especially revealing result is obtained when the switching time corresponding to $\Delta P_{\max}$ is considered, which will be denoted as $t_{\mathrm{Kov}}^{\Delta P_{\max}}$. As shown by the red squares in Fig.~\ref{fig:DeltaPmax}(b),
$t_{\mathrm{Kov}}^{\Delta P_{\max}}$ essentially coincides, over the whole range of $K$, with the time $t_{\dot S,\max}$ at which the entropy production rate reaches its maximum during the direct compression toward $P_{\mathrm{top}}$,
\begin{equation}
t_{\mathrm{Kov}}^{\Delta P_{\max}} = t_{\dot S,\max}.
\label{eq:kovacs_entropy_time}
\end{equation}
%


The correspondence established in Eq.~\eqref{eq:kovacs_entropy_time} provides a direct physical interpretation of the maxima observed in Fig.~\ref{fig:DeltaP}. Since the entropy production rate is quadratic in the diffusive particle currents, $t_{\dot S,\max}$ identifies the stage of the compression at which irreversible internal transport is most intense. The fact that $t_{\mathrm{Kov}}^{\Delta P_{\max}}$ coincides with $t_{\dot S,\max}$ therefore shows that the strongest Kovacs pressure response is generated when the protocol interrupts the system at the point of maximum dissipative structural reorganization. In fact, within a general theory of reciprocal linear memory dynamics, this timing relation can be derived analytically and is exact under certain assumptions~\cite{CompanionLetter}. Remarkably, Fig.~\ref{fig:DeltaPmax}(b) shows that the same correspondence remains quantitatively accurate over the full range of piston mobilities explored here in our nonlinear system, despite the finite amplitude of the compression. Its persistence beyond the linear regime should therefore be regarded as a nontrivial numerical result of the present dynamics, rather than as a direct consequence of the thermodynamic power balance.

\section{Position-matched Kovacs response}
\label{sec:length_results}

\subsection{Piston overshoot and its structural origin}
\label{sec:length_origin}

We now focus on an alternative Kovacs protocol in which the more experimentally accessible wall separation $L$ (or, equivalently, the volume $AL$ for a constant piston area $A$) is used as the matched variable.
Hence, we now impose Eq.~\eqref{eq:length_matching}, retaining the same initial state and first-stage load as in the pressure study. 

\begin{figure}[t]
  \centering
  \includegraphics[width=\columnwidth]{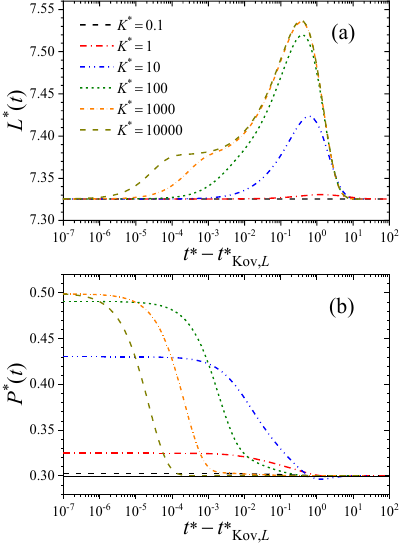}
  \caption{(a) Piston position $L^*(t)$ and (b) fluid pressure on the piston $P^*(t)$ after the external load is reduced from $P_{\mathrm{top}}^*=0.5$ to $P_{\mathrm f}^*=0.3$ at $L^*=L_{\mathrm f}^*=7.3255$. Colors identify the six piston mobilities $K^*$ in both panels. The common logarithmic axis gives the time since the switch for each  mobility, $t^*-t_{\mathrm{Kov},L}^*>0$. Horizontal solid lines mark the final equilibrium values.}
  \label{fig:length_response}
\end{figure}

Panels (a) and (b) of Fig.~\ref{fig:length_response} show,  respectively, the time evolution of the piston position, $L(t)$, and the corresponding internal pressure, $P(t)$. At the switching time $t_{\mathrm{Kov},L}$, the piston has reached its final equilibrium position $L_\mathrm{f}$, yet the compressed density field exerts a pressure that exceeds the imposed external pressure $P_{\mathrm f}$, resulting in a net outward force on the piston. Consequently, $\dot L(t_{\mathrm{Kov},L}^{+})=K\,(P(t_{\mathrm{Kov},L})-P_{\mathrm f})>0$. The piston therefore reverses its motion and expands beyond $L_{\mathrm f}$, continuing to expand as long as the internal pressure exceeds the applied load. As observed in panel (b), at moderate $K$, the internal pressure exhibits a single smooth excursion. 
At large $K$, however, the response separates into two stages characterized by widely different time scales. Immediately after the switch, the fluid still exerts a pressure close to $P_{\mathrm{top}}$, well above the new external load $P_{\mathrm f}$, but only for a very brief period. The piston therefore recoils rapidly until the pressure imbalance is strongly reduced. This fast mechanical relaxation gives rise to the shoulder visible in Fig.~\ref{fig:length_response}(a), accompanied by the sharp pressure drop toward values slightly above $P_{\mathrm f}$ in panel (b). The characteristic time associated with the shoulder scales as $K^{-1}$, so that the shoulder shifts toward earlier times as $K$ increases. 
During the subsequent, much slower relaxation, the particles that accumulated near the piston during preparation diffuse into the slit, gradually reducing the internal pressure. The piston continues to move outward as long as $P(t)>P_{\mathrm f}$, but according to Eq.~\eqref{eq:piston} its velocity decreases as the pressure imbalance narrows. When $P(t)=P_{\mathrm f}$, the piston momentarily stops and $L(t)$ reaches its maximum, $L_{\mathrm{hump}}$, as shown in panel (a). Beyond this point, continued structural relaxation lowers the fluid pressure below $P_{\mathrm f}$, reversing the sign of the net force and driving the piston back toward $L_{\mathrm f}$.

\begin{figure*}[t]
\centering
\includegraphics[width=\textwidth]{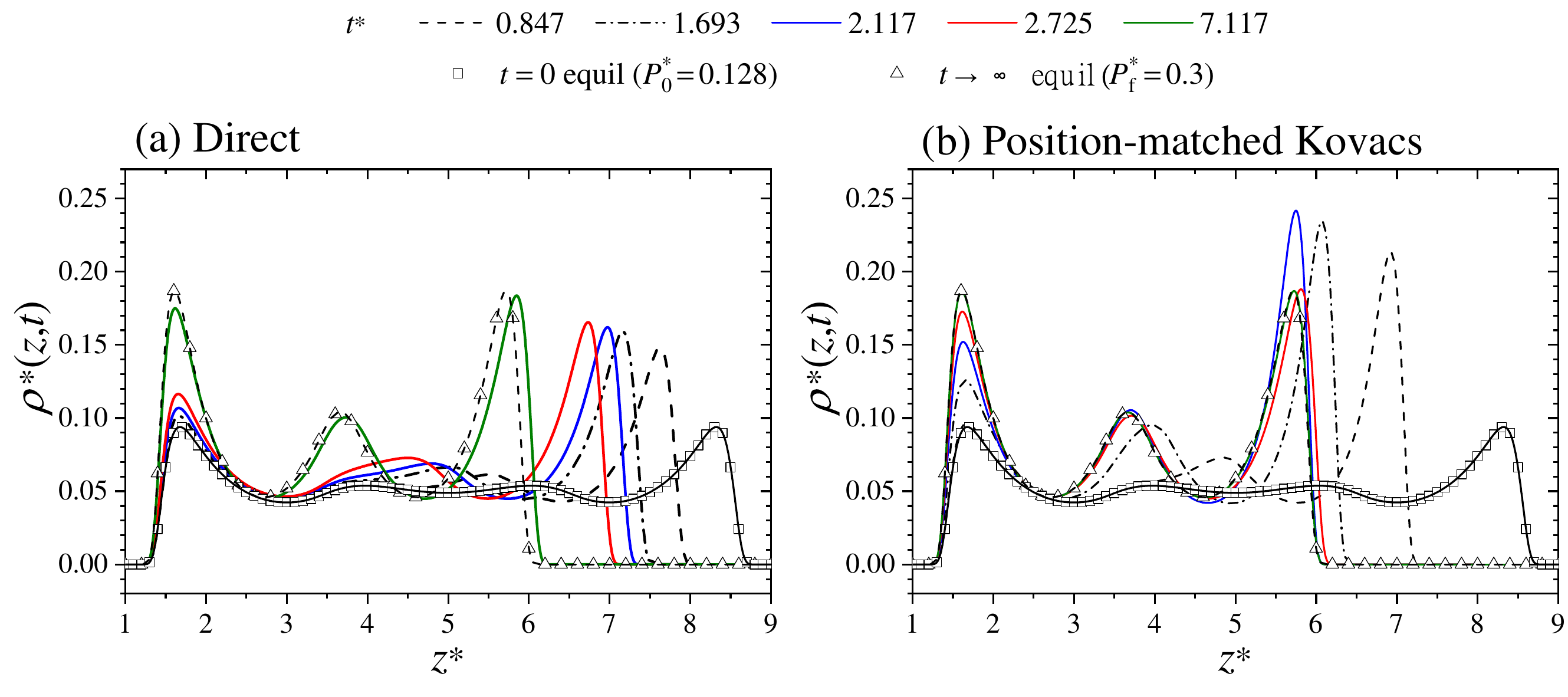}
\caption[Density profiles under direct and position-matched compression.]{Density profiles across the slit at $K^*=10$ and $P_{\mathrm f}^*=0.3$ for (a) direct compression and (b) the position-matched Kovacs protocol. Colors identify the same absolute times in both panels. The switching and hump times refer to the position-matched trajectory in (b). Squares and triangles denote the initial and final equilibrium density profiles, respectively.}
    \label{fig:length_density}
\end{figure*}

The curves for $K^*=10^3$ and $10^4$ collapse beyond the initial shoulder and reach nearly the same maximum. In this high-mobility regime, diffusion governs the evolution of the density profile both during preparation under $P_{\mathrm{top}}$~\cite{MonchoJorda2026Piston} and during the slow post-switch relaxation. As a result, increasing $K$ has little effect on either the time at which the piston reaches $L_{\mathrm f}$ or the density profile at that instant. Thus, all sufficiently fast pistons enter the post-switch dynamics from essentially the same microscopic state. The main effect of increasing $K$ is to shorten the initial mechanical recoil.

The density accumulation that gives rise to this response is visible in Fig.~\ref{fig:length_density} for $K^*=10$, an intermediate mobility at which the two stages are not yet separated. At $L=L_{\mathrm f}$, the density profile prepared under $P_{\mathrm{top}}$ retains an excess accumulation near the mobile wall relative to equilibrium at that same piston position (see blue curve in Fig.~\ref{fig:length_density}(b)). The abrupt reduction of the external load leaves this profile unchanged at the instant of switching. Its force on the piston initially drives expansion, while diffusion redistributes the excess density. This contrasts with pressure matching, which cancels the instantaneous piston velocity at the switch but does not match its position.

$L_{\mathrm{hump}}$ does not correspond to an equilibrium state either. At this point, $P(t)=P_\mathrm{f}$ (and hence $\dot L=0$), so the piston momentarily comes to rest. However, the piston is located beyond its final equilibrium position, $L_{\mathrm{hump}}>L_\mathrm{f}$, and the density field is still out of equilibrium. Diffusion continues to redistribute particles away from the piston, lowering the internal pressure below $P_{\mathrm f}$ and thereby driving the piston back toward its final equilibrium position.



\subsection{Dependence on the target pressure and mobility}
\label{sec:length_targets}

\begin{figure}[t]
\centering
\includegraphics[width=\columnwidth]{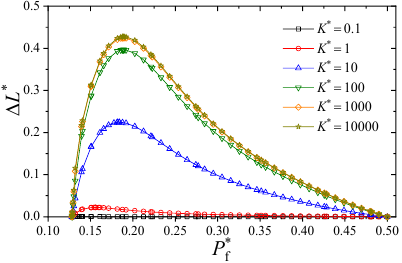}
\caption[Target-pressure dependence of the position hump for six mobilities.]{Position-hump amplitude $\Delta L^*$ versus target pressure for $K^*=0.1$, $1$, $10$, $100$, $10^3$, and $10^4$, with $P_{\mathrm{top}}^*=0.5$. Each pressure switch is performed when $L(t_{\mathrm{Kov},L})=L_\mathrm{f}=L_{\mathrm{eq}}(P_{\mathrm f})$. Symbols mark the calculated humps and lines connect neighboring targets.}
    \label{fig:length_targets}
\end{figure}

Fig.~\ref{fig:length_targets} shows the position-hump amplitude $\Delta L$ for different target pressures $P_{\mathrm f}$ while enforcing the Kovacs position-matching protocol. As observed, $\Delta L$ vanishes at both limiting targets and has a maximum in between. At $P_{\mathrm f}=P_0$, position matching is satisfied in the initial equilibrium state and $t_{\mathrm{Kov},L}=0$, that is, no preparation is required, whereas, in the limit $P_{\mathrm f}\to P_{\mathrm{top}}$, the magnitude of the external pressure jump at $t_{\mathrm{Kov},L}$ vanishes. In both limits, the two-step protocol approaches a direct protocol.

The maximum at intermediate $P_{\mathrm f}$ results from a competition between these two limits. Increasing $P_{\mathrm f}$ above $P_0$ shifts the switch to later times along the preparation trajectory, allowing a progressively stronger nonequilibrium density profile to develop under $P_{\mathrm{top}}$ and thereby increasing the memory available to drive the piston after the switch. At the same time, however, increasing $P_{\mathrm f}$ reduces the pressure change $P_{\mathrm{top}}-P_{\mathrm f}$ at the second step and therefore weakens the resulting piston excursion. The largest position hump is consequently obtained at an intermediate target pressure, where a sufficiently pronounced nonequilibrium density profile has been generated while the change in external load remains large enough to produce a strong response. The physical origin of this optimal switching condition will be examined in more detail below.

Note that the target pressure at which $\Delta L$ is maximal shifts systematically toward larger $P_{\mathrm f}$ as the piston mobility increases, showing that the state producing the strongest piston position memory is selected progressively later along the common preparation trajectory. Fig.~\ref{fig:length_targets} also reveals the saturation of the piston position response as $K$ increases. This regime is not present in the case of the pressure-matched Kovacs response, and has a direct consequence for the mobility dependence of $\Delta L_\mathrm{max}$. Indeed, while the maximum pressure hump decays at sufficiently large $K$ (see Fig.~\ref{fig:DeltaPmax}), Fig.~\ref{fig:length_selector}(a) shows that the largest piston excursion, $\Delta L_\mathrm{max}$, increases from a very weak quasistatic response toward a high-mobility plateau, rather than decreasing again at large $K$. At low mobility the situation is reversed. The piston is slow and the density profile stays close to equilibrium during the preparation, with a small lag proportional to the piston velocity. At the position-matched switch, this lag produces a pressure excess proportional to $K$ that relaxes on a diffusive time scale independent of $K$ to leading order, so integrating the piston velocity $\dot L=K(P-P_{\mathrm f})$ gives $\Delta L_{\max}\propto K^{2}$ shown in Fig.~\ref{fig:length_selector}(a).

The same picture explains why the pressure hump disappears at high mobility while the position hump does not. With pressure matching, a fast piston reaches $P_{\mathrm f}$ almost at once, before diffusion has had time to act. With position matching, the piston must travel the full distance to $L_{\mathrm f}$ under the higher load, which takes a diffusive time. By then, a pronounced particle accumulation has developed near the wall, and its relaxation moves the piston. The same relaxation is the source of the larger fluid entropy production in Fig.~\ref{fig:Delta_SW}. At $K^*=10^4$, position matching produces about $2.8$ times as much fluid entropy as either pressure matching or direct compression. The largest hump grows by more than two orders of magnitude between $K^*=0.1$ and $10$.

\subsection{Stored free energy and maximal piston excursion}
\label{sec:length_energy}

We now investigate how the switching time that maximizes the length hump can be identified from the nonequilibrium thermodynamic state of the system at the switch. For the pressure response, the corresponding switching time was found to coincide with the maximum particle dissipation along the preparation trajectory (see Fig.~\ref{fig:DeltaPmax}(b)). For the piston position response, we instead develop an energetic criterion based on the nonequilibrium free energy stored in the unrelaxed density profile. After the switch, this stored free energy can be partly converted into outward piston displacement against the final external load, thereby setting an upper limit to the resulting excursion. We first formulate this idea as a thermodynamic bound on $\Delta L$ and then examine whether maximizing this bound provides a reliable criterion for selecting the switching time that produces the largest position hump.

\begin{figure}[t]
\centering
\includegraphics[width=\columnwidth]{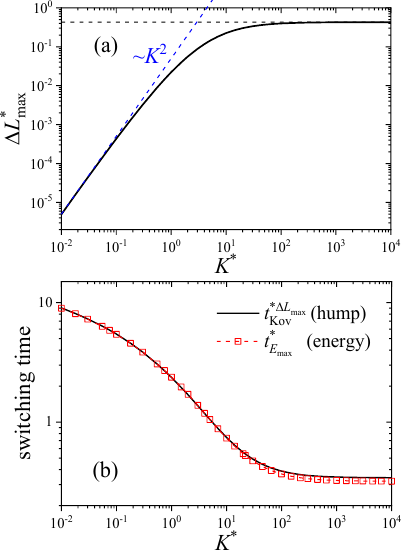}
\caption[Largest piston position excursion and energetic switching criterion at 37 mobilities.]{Position counterpart of Fig.~\ref{fig:DeltaPmax}. (a) Largest position piston excursion $\Delta L_{\max}^*$ over target pressures. (b) Switching times maximizing the measured excursion ($t_\mathrm{Kov}^{{\Delta L}_\mathrm{max}}$, solid line) and the energetic length ($t_{E,\mathrm{max}}$, open squares). Symbols are independent evaluations at each mobility, and lines connect neighboring values.}
    \label{fig:length_selector}
\end{figure}


We denote by $\tau\equiv t_{\mathrm{Kov},L}$ the switching time at which the piston reaches the equilibrium separation associated with a given target pressure $P_{\mathrm f}$, $L_\tau\equiv L(\tau)=L_{\mathrm{eq}}(P_{\mathrm f})$, and by $\rho_\tau$ the corresponding nonequilibrium density profile. The nonequilibrium excess free energy stored in this switching state is then
\begin{equation}
\Delta\mathcal F_{\mathrm{neq}}(\tau)
=\mathcal F[\rho_\tau,L_\tau]-\mathcal F_{\mathrm{eq}}(L_\tau),
\label{eq:length_stored_energy}
\end{equation}
where $\mathcal F_{\mathrm{eq}}(L)$ is the minimum of the complete functional at fixed $L$ and $N/A$, that is, the free energy of the fluid fully relaxed at that separation. Hence, $\Delta\mathcal F_{\mathrm{neq}}\geq0$. During the initial compression, free energy is stored in the density inhomogeneities generated by the moving piston, while diffusive relaxation continuously releases this stored free energy. Since $\Delta\mathcal F_{\mathrm{neq}}$ vanishes 
both in the initial and final equilibrium states of the 
preparation, it must reach a maximum at some intermediate time.

After the switch, the load $P_{\mathrm f}=P_{\mathrm{eq}}(L_\tau)$ is fixed. Moving the piston outward by $x$ costs at least the free energy needed when the fluid is fully relaxed at the new separation,
\begin{align}
\Phi_f(x)&=\mathcal F_{\mathrm{eq}}(L_\tau+x)-\mathcal F_{\mathrm{eq}}(L_\tau)
             +A P_{\mathrm f}x\nonumber\\
&=A\int_{L_\tau}^{L_\tau+x}\!\big[P_{\mathrm f}-P_{\mathrm{eq}}(\ell)\big]\,d\ell,
\label{eq:length_mechanical_cost}
\end{align}
where $d\mathcal F_{\mathrm{eq}}/dL=-A P_{\mathrm{eq}}$. The equilibrium pressure decreases with $L$ on the branch explored. Beyond $L_\tau$ the relaxed fluid therefore pushes with less than the load, and $\Phi_f(x)$ increases with $x$.

We define the energetic bound $\ell_E$ as the maximum outward displacement attainable if the free energy stored at the switching state were entirely converted into work against the final external load:
\begin{equation}
\Phi_f\big(\ell_E(\tau)\big)=\Delta\mathcal F_{\mathrm{neq}}(\tau).
\label{eq:length_energy_root}
\end{equation}
This quantity is determined entirely by the switching state and the equilibrium equation of state, without requiring any integration of the post-switch dynamics.

The actual piston excursion is therefore bounded above by $\ell_E$. This follows from the monotonic decrease of the nonequilibrium potential $\mathcal G_f=\mathcal F+A P_{\mathrm f}L$ after the switch. Indeed, combining Eqs.~\eqref{eq:piston} and \eqref{eq:free_energy_balance} gives
\begin{equation}
-\dot{\mathcal G}_f
=T\dot S+A K(P-P_{\mathrm f})^2\geq0,
\label{eq:length_gibbs_balance}
\end{equation}
where the second term is the frictional dissipation of the piston. At the switching time, the excess of $\mathcal G_f$ above its final equilibrium value is precisely $\Delta\mathcal F_{\mathrm{neq}}(\tau)$. At any subsequent time, this excess can be decomposed into the nonnegative nonequilibrium free-energy excess at the instantaneous piston position and the equilibrium free-energy cost $\Phi_f(L-L_\tau)$ associated with the piston displacement. Since $\mathcal G_f$ decreases monotonically after the switch, it follows that $\Phi_f(L-L_\tau)\leq \Delta\mathcal F_{\mathrm{neq}}(\tau)$ throughout the subsequent evolution, and therefore
\begin{equation}
\Delta L(\tau)\leq\ell_E(\tau).
\label{eq:length_energy_bound}
\end{equation}

For a small excursion the equilibrium pressure can be linearized around $L_\tau$, $P_{\mathrm{eq}}(\ell)\simeq P_{\mathrm f}-\kappa_{\mathrm{eq}}(\ell-L_\tau)$, where $\kappa_{\mathrm{eq}}=-dP_{\mathrm{eq}}/dL$ is the stiffness of the confined fluid. Eq.~\eqref{eq:length_mechanical_cost} then gives the energy of a spring, $\Phi_f(x)\simeq A\kappa_{\mathrm{eq}}x^2/2$, and Eq.~\eqref{eq:length_energy_root} becomes
\begin{equation}
\ell_E\simeq\left[\frac{2\Delta\mathcal F_{\mathrm{neq}}}{A\kappa_{\mathrm{eq}}}\right]^{1/2}.
\label{eq:length_harmonic_bound}
\end{equation}
$\ell_E$ thus depends on the ratio of stored energy to stiffness. For constant stiffness, maximizing $\ell_E$ is equivalent to maximizing the stored free energy. This provides a 
connection to the general linear theory developed in Ref.~\cite{CompanionLetter}. The present study on colloids, however, does not rely on linear response and accounts for the variation of the equilibrium stiffness during compression 
through the full nonlinear equation of state.

We define $t_{E,\mathrm{max}}=\arg\max_\tau\ell_E(\tau)$ as the switching time selected by the energetic criterion and compare it in Fig.~\ref{fig:length_selector}(b) with $t_\mathrm{Kov}^{{\Delta L}_\mathrm{max}}=\arg\max_\tau\Delta L(\tau)$, the actual switching time that produces the largest hump in the piston position. As observed, both times follow the same trend over six decades in mobility. The energetic criterion selects a slightly earlier switch, by about $1\%$ at $K^*=10$ and by less than $7\%$ over the whole range. Since $\Delta L(\tau)$ varies slowly near its maximum, switching at $t_{E,\mathrm{max}}$ instead of $t_\mathrm{Kov}^{{\Delta L}_\mathrm{max}}$ lowers the hump height by about $0.1\%$ at most.
The agreement improves for smaller pressure jumps.
Reducing $P_{\mathrm{top}}^*$ from $0.5$ to $0.3$ and
$0.15$ lowers the timing discrepancy from $1.2\%$ to
$0.8\%$ and $0.3\%$ at $K^*=10$, and from $6.5\%$ to
$4.7\%$ and $1.3\%$ at $K^*=10^4$. This trend is
consistent with approaching the linear-response regime addressed in Ref.~\cite{CompanionLetter}. At finite compression, the close 
agreement of the two switching times is a numerical finding 
rather than a consequence of the thermodynamic bound itself. 
Nevertheless, it provides a useful way of identifying 
preparations that produce a strong memory response without 
having to simulate the subsequent two-step dynamics.
\section{Conclusions}
\label{sec:conclusions}

We have investigated Kovacs memory in a hard-sphere colloidal suspension driven by an overdamped mobile piston, comparing pressure and piston position as the observables defining the switch. In both cases, matching a macroscopic equilibrium value leaves a spatial density field that retains information about the preceding compression. The later response is generated by diffusive redistribution of that field coupled to the mechanical force balance.

Pressure matching produces an undershoot whose amplitude is largest at intermediate piston mobility. Its suppression at large mobility is consistent with the increasingly tight relation between fluid pressure and applied load. Across the studied targets, the switch producing the largest pressure hump closely follows the maximum of particle entropy production along the preparation. The equality of pressure at the switch does not eliminate either diffusive currents or the need for further structural relaxation.

Position matching instead produces an overshoot of the piston position. Its largest amplitude grows toward a finite high-mobility limit, showing that the weak pressure signature at large $K$ is not sufficient evidence for an absence of memory. The two switches also leave distinct thermodynamic signatures. At $P_{\mathrm f}^*=0.3$ and $K^*=10^4$, position matching generates $2.8$ times as much irreversible entropy within the fluid as direct compression or pressure matching. Within a position-matched trajectory, a finite displacement can persist after the initial mechanical transient even when the pressure imbalance has become small.

For the piston position response, we introduced an energetic construction combining the nonequilibrium excess free energy at fixed instantaneous confinement with the equilibrium equation of state. The resulting $\ell_E$ bounds the positive piston excursion. Maximizing it provides a quantitatively useful approximate selector for the largest piston position hump in the protocols tested. Whereas the energetic bound follows directly from thermodynamic considerations, the close agreement between the two maximizing times is a nontrivial dynamical result established numerically.

The spatially resolved results complement the exact linear
selection rules of the general theory of Ref.~\cite{CompanionLetter} by revealing their finite-compression behavior and the nonlinear energetic cost of a piston excursion. In particular, a weak pressure
hump at high mobility can coexist with a finite position hump,
while dissipation makes the actual excursion substantially
smaller than its energetic bound. These results motivate more general, nonlinear reduced descriptions that retain the relevant spatial modes or memory kernels~\cite{LapollaGodec2021,schilling2022,DaltonNetz2025}, with particular attention to how their weights depend on the observable and the switching state. Extending the analysis to responsive colloids would introduce additional internal particle degrees of freedom~\cite{Lin:PRE,Baul2021,moncho:DDFT,GrohDzubiella2025Kovacs} and allow their interplay with boundary-induced density memory to be tested. 

\acknowledgments

A.M.J. and J.L.M. acknowledge grant no. PID2022-136540NB-I00 awarded by MICIU/AEI/10.13039/501100011033 and ERDF, a way of making Europe, as well as Project No. A-EXP-359-UGR23, co-funded by Junta de Andalucía-Consejería de Universidad, Investigación e Innovación and by the European Union under the FEDER Andalucía 2021–2027 program, and also acknowledge the research project proposal ``Steering adaptive dynamics and structural coupling in core-shell microgels under external stimuli (TACTIS)" submitted to the 2026 call for Fundamental Research Projects (Line 1) funded by Junta de Andaluc\'ia. M.L.J. acknowledges grant No. PID2024-161166NB-I00 funded by MICIU/AEI/10.13039/501100011033. J.D. acknowledges funding by the Deutsche Forschungsgemeinschaft (DFG) via the Research Unit FOR 5099 “Reducing complexity of nonequilibrium systems” (Project No. 431945604). The authors thank the Servicio de Supercomputación UGR and PROTEUS, the supercomputing center of the Institute Carlos I for Theoretical and Computational Physics, for the computational time provided. We thank Dr. Sebastien Groh and Pascal Klein (Univ. Freiburg, Germany) for helpful and inspiring discussions.

\bibliography{DDFT_HS}

@PREAMBLE{
    "\providecommand{\noopsort}[1]{}" 
    # "\providecommand{\singleletter}[1]{#1}%" 
}

@article{schilling2022,
  title={{Coarse-grained modelling out of equilibrium}},
  author={Schilling, Tanja},
  journal={Phys. Rep.},
  volume={972},
  pages={1--45},
  year={2022},
  publisher={Elsevier}
}

@article{LapollaGodec2021,
  author  = {Lapolla, Alessio and Godec, Alja{\v z}},
  title   = {Toolbox for quantifying memory in dynamics
             along reaction coordinates},
  journal = {Physical Review Research},
  volume  = {3},
  number  = {2},
  pages   = {L022018},
  year    = {2021},
  doi     = {10.1103/PhysRevResearch.3.L022018}
}

@article{DaltonNetz2025,
  author  = {Dalton, Benjamin A. and Klimek, Anton and
             Kiefer, Henrik and Br{\"u}nig, Florian N. and
             Colinet, H{\'e}l{\`e}ne and Tepper, Lucas and
             Abbasi, Amir and Netz, Roland R.},
  title   = {Memory and Friction: From the Nanoscale to the Macroscale},
  journal = {Annual Review of Physical Chemistry},
  volume  = {76},
  pages   = {431--454},
  year    = {2025},
  doi     = {10.1146/annurev-physchem-082423-031037}
}

@article{moncho:DDFT, 
title ={{Nonequilibrium relaxation of soft responsive colloids}},
author={Jos{\'e} L{\'o}pez-Molina and S{\'e}bastien Groh and Arturo Moncho-Jord{\'a} and {Joachim Dzubiella}},
journal={J. Chem. Phys.}, 
doi={10.1063/5.0221903},
volume={161},
pages={094902},
year={2024}
}

@article{Schmidt2022,
author = {Schmidt, Matthias},
doi = {10.1103/RevModPhys.94.015007},
journal = {Rev. Mod. Phys.},
number = {1},
pages = {015007},
title = {{Power functional theory for many-body dynamics}},
volume = {94},
year = {2022}
}

@article{Lin:PRE,
  title = {{Structure and position-dependent properties of inhomogeneous suspensions of responsive colloids}},
  author = {Lin, Yi-Chen and Rotenberg, Benjamin and Dzubiella, Joachim},
  journal = {Phys. Rev. E},
  volume = {102},
  issue = {4},
  pages = {042602},
  numpages = {13},
  year = {2020},
  month = {Oct},
  publisher = {American Physical Society},
  doi = {10.1103/PhysRevE.102.042602},
  url = {https://link.aps.org/doi/10.1103/PhysRevE.102.042602}
}

@article{Seifert_2012,
doi = {10.1088/0034-4885/75/12/126001},
url = {https://dx.doi.org/10.1088/0034-4885/75/12/126001},
year = {2012},
month = {nov},
publisher = {IOP Publishing},
volume = {75},
number = {12},
pages = {126001},
author = {Udo Seifert},
title = {Stochastic thermodynamics, fluctuation theorems and molecular machines},
journal = {Rep. Prog. Phys.}
}

@article{Baul2021,
	OPTarchivePrefix = {arXiv},
	OPTarxivId = {2011.03398},
	author = {Baul, Upayan and Dzubiella, Joachim},
	doi = {10.1088/1361-648X/abdbaa},
	OPTeprint = {2011.03398},
	issn = {0953-8984},
	journal = {J. Phys.: Condens. Matter},
	month = {apr},
	number = {17},
	pages = {174002},
	pmid = {33443239},
	publisher = {IOP Publishing},
	title = {{{Structure and dynamics of responsive colloids with dynamical polydispersity}}},
	url = {https://iopscience.iop.org/article/10.1088/1361-648X/abdbaa},
	volume = {33},
	year = {2021}
}

@article{archer2004,
    author = {Archer, A. J. and Evans, R.},
    title = {Dynamical density functional theory and its application to spinodal decomposition},
    journal = {J. Chem. Phys.},
    volume = {121},
    number = {9},
    pages = {4246-4254},
    year = {2004},
    month = {09},
    issn = {0021-9606},
    doi = {10.1063/1.1778374}
}

@article{espanol2009,
    author = {Español, Pep and Löwen, Hartmut},
    title = {Derivation of dynamical density functional theory using the projection operator technique},
    journal = {J. Chem. Phys.},
    volume = {131},
    number = {24},
    pages = {244101},
    year = {2009},
    month = {12},
    issn = {0021-9606},
    doi = {10.1063/1.3266943},
    url = {https://doi.org/10.1063/1.3266943}
}

@article{Archer2009,
  author  = {Archer, Andrew J.},
  title   = {Dynamical density functional theory for molecular and colloidal fluids: a microscopic approach to fluid mechanics},
  journal = {J. Chem. Phys.},
  volume  = {130},
  pages   = {014509},
  year    = {2009},
  doi     = {10.1063/1.3054633}
}

@article{roth2010fundamental,
  author  = {Roth, Roland},
  title   = {Fundamental measure theory for hard-sphere mixtures: A review},
  journal = {J. Phys.: Condens. Matter},
  volume  = {22},
  number  = {6},
  pages   = {063102},
  year    = {2010},
  doi     = {10.1088/0953-8984/22/6/063102}
}

@article{marconi1999dynamic,
  author  = {Marconi, Umberto M. B. and Tarazona, Pedro},
  title   = {Dynamic density functional theory of fluids},
  journal = {J. Chem. Phys.},
  volume  = {110},
  number  = {16},
  pages   = {8032--8044},
  year    = {1999},
  doi     = {10.1063/1.478705}
}

@article{rosenfeld1989free,
  author  = {Rosenfeld, Yasha},
  title   = {Free-energy model for the inhomogeneous hard-sphere fluid mixture and density-functional theory of freezing},
  journal = {Phys. Rev. Lett.},
  volume  = {63},
  number  = {9},
  pages   = {980--983},
  year    = {1989},
  doi     = {10.1103/PhysRevLett.63.980}
}

@article{hansengoos2006density,
  author  = {Hansen-Goos, Hendrik and Roth, Roland},
  title   = {Density functional theory for hard-sphere mixtures: the {White Bear} version mark {II}},
  journal = {J. Phys.: Condens. Matter},
  volume  = {18},
  number  = {37},
  pages   = {8413--8425},
  year    = {2006},
  doi     = {10.1088/0953-8984/18/37/002}
}

@article{GrohDzubiella2025Kovacs,
  author  = {Groh, S{\'e}bastien and Dzubiella, Joachim},
  title   = {Kovacs-like memory effect in dense liquids of responsive colloids},
  journal = {New J. Phys.},
  volume  = {27},
  pages   = {125003},
  year    = {2025},
  doi     = {10.1088/1367-2630/ae259a}
}

@article{MonchoJorda2026Piston,
  author  = {Moncho-Jord{\'a}, Arturo and L{\'o}pez-Molina, Jos{\'e}
             and Dzubiella, Joachim},
  title   = {Nonequilibrium (thermo)dynamics of colloids under mobile piston compression},
  journal = {Phys. Rev. E},
  volume  = {114},
  pages   = {015403},
  year    = {2026},
  doi     = {10.1103/f92g-rhsm}
}

@article{Kovacs1963,
  author  = {Kovacs, A. J.},
  title   = {Transition vitreuse dans les polym{\`e}res amorphes. {\'E}tude ph{\'e}nom{\'e}nologique},
  journal = {Adv. Polym. Sci.},
  volume  = {3},
  pages   = {394--507},
  year    = {1963},
  doi     = {10.1007/BFb0050366}
}

@article{KovacsAklonis1979,
  author  = {Kovacs, A. J. and Aklonis, J. J. and Hutchinson, J. M. and Ramos, A. R.},
  title   = {Isobaric volume and enthalpy recovery of glasses. II. A transparent multiparameter theory},
  journal = {J. Polym. Sci.: Polym. Phys. Ed.},
  volume  = {17},
  pages   = {1097--1162},
  year    = {1979},
  doi     = {10.1002/pol.1979.180170701}
}

@article{Bertin2003Kovacs,
  author  = {Bertin, E. M. and Bouchaud, J.-P. and Drouffe, J.-M. and Godr{\`e}che, C.},
  title   = {The {Kovacs} effect in model glasses},
  journal = {J. Phys. A: Math. Gen.},
  volume  = {36},
  pages   = {10701--10719},
  year    = {2003},
  doi     = {10.1088/0305-4470/36/43/003}
}

@article{MossaSciortino2004Kovacs,
  author  = {Mossa, Stefano and Sciortino, Francesco},
  title   = {Crossover (or {Kovacs}) Effect in an Aging Molecular Liquid},
  journal = {Phys. Rev. Lett.},
  volume  = {92},
  pages   = {045504},
  year    = {2004},
  doi     = {10.1103/PhysRevLett.92.045504}
}

@article{Aquino2006Kovacs,
  author  = {Aquino, Gerardo and Leuzzi, Luca and Nieuwenhuizen, Theo M.},
  title   = {Kovacs effect in a model for a fragile glass},
  journal = {Phys. Rev. B},
  volume  = {73},
  pages   = {094205},
  year    = {2006},
  doi     = {10.1103/PhysRevB.73.094205}
}

@article{PradosBrey2010Kovacs,
  author  = {Prados, Antonio and Brey, J. J.},
  title   = {The {Kovacs} effect: a master equation analysis},
  journal = {J. Stat. Mech.: Theory Exp.},
  volume  = {2010},
  pages   = {P02009},
  year    = {2010},
  doi     = {10.1088/1742-5468/2010/02/P02009}
}

@article{DiezemannHeuer2011Kovacs,
  author  = {Diezemann, Gregor and Heuer, Andreas},
  title   = {Memory effects in the relaxation of the {Gaussian} trap model},
  journal = {Phys. Rev. E},
  volume  = {83},
  pages   = {031505},
  year    = {2011},
  doi     = {10.1103/PhysRevE.83.031505}
}

@article{PeyrardGarden2020Kovacs,
  author  = {Peyrard, Michel and Garden, Jean-Luc},
  title   = {Memory effects in glasses: Insights into the thermodynamics of out-of-equilibrium systems revealed by a simple model of the {Kovacs} effect},
  journal = {Phys. Rev. E},
  volume  = {102},
  pages   = {052122},
  year    = {2020},
  doi     = {10.1103/PhysRevE.102.052122}
}

@article{PradosTrizac2014Kovacs,
  author  = {Prados, A. and Trizac, E.},
  title   = {Kovacs-Like Memory Effect in Driven Granular Gases},
  journal = {Phys. Rev. Lett.},
  volume  = {112},
  pages   = {198001},
  year    = {2014},
  doi     = {10.1103/PhysRevLett.112.198001}
}

@article{Lahini2017Memory,
  author  = {Lahini, Yoav and Gottesman, Omer and Amir, Ariel and Rubinstein, Shmuel M.},
  title   = {Nonmonotonic Aging and Memory Retention in Disordered Mechanical Systems},
  journal = {Phys. Rev. Lett.},
  volume  = {118},
  pages   = {085501},
  year    = {2017},
  doi     = {10.1103/PhysRevLett.118.085501}
}

@article{Kursten2017Kovacs,
  author  = {K{\"u}rsten, R{\"u}diger and Sushkov, Vladimir and Ihle, Thomas},
  title   = {Giant Kovacs-Like Memory Effect for Active Particles},
  journal = {Phys. Rev. Lett.},
  volume  = {119},
  pages   = {188001},
  year    = {2017},
  doi     = {10.1103/PhysRevLett.119.188001}
}

@article{MandalTapiasSollich2021,
  author  = {Mandal, Rituparno and Tapias, Diego and Sollich, Peter},
  title   = {Memory in non-monotonic stress response of an athermal disordered solid},
  journal = {Phys. Rev. Research},
  volume  = {3},
  pages   = {043153},
  year    = {2021},
  doi     = {10.1103/PhysRevResearch.3.043153}
}

@article{Di2011ColloidalRecovery,
  author  = {Di, Xiaojun and Win, K. Z. and McKenna, Gregory B. and Narita, Tetsuharu and Lequeux, Fran{\c{c}}ois and Pullela, Srinivasa Rao and Cheng, Zhengdong},
  title   = {Signatures of Structural Recovery in Colloidal Glasses},
  journal = {Phys. Rev. Lett.},
  volume  = {106},
  pages   = {095701},
  year    = {2011},
  doi     = {10.1103/PhysRevLett.106.095701}
}

@article{PengMcKenna2016ColloidalKovacs,
  author  = {Peng, Xiaoguang and McKenna, Gregory B.},
  title   = {Physical aging and structural recovery in a colloidal glass subjected to volume-fraction jump conditions},
  journal = {Phys. Rev. E},
  volume  = {93},
  pages   = {042603},
  year    = {2016},
  doi     = {10.1103/PhysRevE.93.042603}
}

@article{Chen2023ColloidalGelMemory,
  author  = {Chen, Yihao and Zhang, Qingteng and Ramakrishnan, Subramanian and Leheny, Robert L.},
  title   = {Memory in aging colloidal gels with time-varying attraction},
  journal = {J. Chem. Phys.},
  volume  = {158},
  pages   = {024906},
  year    = {2023},
  doi     = {10.1063/5.0126432}
}

@article{Mandal2025ColloidalKovacs,
  author  = {Mandal, Maitri and Ghadai, Abhishek and Mandal, Rituparno and Majumdar, Sayantan},
  title   = {Kovacs-like memory effect in a sheared colloidal glass: role of non-affine flows},
  journal = {Soft Matter},
  volume  = {21},
  pages   = {2958--2966},
  year    = {2025},
  doi     = {10.1039/D4SM01514B}
}

@article{Keim2019Memory,
  author  = {Keim, Nathan C. and Paulsen, Joseph D. and Zeravcic, Zorana and Sastry, Srikanth and Nagel, Sidney R.},
  title   = {Memory formation in matter},
  journal = {Rev. Mod. Phys.},
  volume  = {91},
  pages   = {035002},
  year    = {2019},
  doi     = {10.1103/RevModPhys.91.035002}
}

@article{Patron2023Memory,
  author  = {Patr{\'o}n, A. and S{\'a}nchez-Rey, B. and Plata, C. A. and Prados, A.},
  title   = {Non-equilibrium memory effects: Granular fluids and beyond},
  journal = {EPL},
  volume  = {143},
  pages   = {61002},
  year    = {2023},
  doi     = {10.1209/0295-5075/acf7e5}
}

@article{Ibanez2026,
  author  = {Ibáñez, Miguel and Rica-Alarcón, Raúl A. and Jiménez, María L.},
  title   = {Memory-aware acceleration of orientational dynamics in nanoparticle suspensions},
  journal = {Reports on Progress in Physics},
  volume  = {89},
  pages   = {068005},
  year    = {2026},
  doi     = {10.1088/1361-6633/ae75a3}
}

@unpublished{CompanionLetter,
  author = {Degro, Andr{\'e} and L{\'o}pez-Molina, Jos{\'e} and Moncho-Jord{\'a}, Arturo and Dzubiella, Joachim},
  title = {Memory Storage and Dissipation Select Maximal {Kovacs} Response},
  year = {2026},
  note = {Manuscript in preparation}
}

\end{document}